\documentclass[11pt,letterpaper]{article}
\usepackage[margin=1.07in,top=1.0in,bottom=1.0in,headheight=14pt,headsep=18pt]{geometry}
\usepackage[T1]{fontenc}
\usepackage{lmodern,amsmath,amssymb,amsthm,mathtools,booktabs,microtype}
\usepackage{fancyhdr,enumitem,xcolor,tikz}
\usepackage[font=small,labelfont=bf]{caption}
\definecolor{ink}{HTML}{153653}
\definecolor{accent}{HTML}{116760}
\colorlet{navy}{ink}\colorlet{sea}{accent}\definecolor{rust}{HTML}{923D24}
\usepackage[colorlinks=true,linkcolor=accent,citecolor=accent,urlcolor=accent,
  pdfauthor={Navneel Singhal},pdftitle={The sharp free-order prophet inequality},
  pdfsubject={Optimal stopping with order selection},bookmarksnumbered]{hyperref}
\ifdefined\pdfinfoomitdate\pdfinfoomitdate=1\fi
\ifdefined\pdftrailerid\pdftrailerid{}\fi
\newtheorem{theorem}{Theorem}
\newtheorem{lemma}[theorem]{Lemma}
\newtheorem{prop}[theorem]{Proposition}
\newcommand{\E}{\mathbb E}
\newcommand{\Prob}{\mathbb P}
\newcommand{\ga}{\Gamma_\star}
\newcommand{\ee}{\mathrm e}
\newcommand{\dd}{\,\mathrm d}
\newcommand{\one}{\mathbf 1}
\newcommand{\T}{\mathcal T}
\newcommand{\C}{\mathcal C}
\setlist{itemsep=3pt,topsep=4pt}
\begin{document}
\thispagestyle{plain}
\setlength{\abovedisplayskip}{9pt plus 2pt minus 2pt}\setlength{\belowdisplayskip}{9pt plus 2pt minus 2pt}
\begin{center}
{\LARGE\bfseries The sharp free-order prophet inequality\par}
\medskip{\large Navneel Singhal\par}
\end{center}
\begin{abstract}
Given independent nonnegative random variables with known laws,
a player chooses their order and may stop at one of them.
Assume the expected maximum is positive and finite. We prove
that the best guaranteed fraction of this benchmark is the classical
constant $\ga\approx0.74544033$ for independent, identically distributed (IID) offers.
For $n$ variables, some fixed order and stopping rule guarantee
the larger fraction $\ga+3\cdot10^{-8}/n$.

We use the arrival-time construction of Peng and Tang.
For continuous laws with positive densities, each variable
is to be selected, conditional on its value, with a prescribed
fraction of its probability of being the largest. The resulting
inspection measures may have mass greater than one. We vary
the speeds at which the acceptance regions grow, choosing them
jointly by a fixed point argument so that a weighted average
of the masses is arbitrarily close to the largest. At the
IID constant the average tends to one for equally fast
IID offers. Analytic and computer-assisted estimates give
a strict margin for every finite family.

The Lean~4 formalization and earlier versions of this work
are available on \href{https://github.com/NavneelSinghal/prophet-inequalities}{GitHub}.
\end{abstract}

\section{Introduction}\label{intro}
With just two offers, choosing the order can eliminate the
prophet's advantage entirely. Suppose one offer is worth $1$ for
certain and the other pays $0$ or $2$ with equal probabilities.
If the player sees the $1$ first, accepting it and waiting for
the second offer are both worth $1$. In the reverse order the
player always gets the larger of the two.

For IID offers the player gains nothing
from choosing the order. This suggests that the IID case
might be the worst one. The difficulty with this reasoning
is that different laws also change the stopping problem.
We prove that the freedom to order the offers compensates
for this change, in the sense that the two problems have
the same sharp constant.

Let $X_1,\ldots,X_n$ be independent nonnegative random variables.
The player knows their distributions. We assume
\[
                  0<M:=\E\max_{1\le i\le n} X_i<\infty .
\]
Before observing any values, a player chooses a permutation of
the indices (or \emph{labels}) and then inspects the offers in
that order. At each inspection the player may stop and take the
current offer or reject it irrevocably. Taking nothing pays zero.
Write $V$ for the supremum of the expected reward over all
permutations and stopping rules.

For IID offers, Hill and Kertz~\cite{hk} determined the
infimum of $V/M$ at each fixed horizon. Kertz~\cite{kertz}
identified the limit $\ga\approx0.74544033$ of these infima,
and Correa et al.~\cite{correa} established the guarantee $\ga$
for every horizon. In particular, no choice of order can give
a higher guarantee uniformly over all horizons.

Peng and Tang \cite{pt22} used independent random inspection times
and a common value threshold at each time to guarantee about
$0.7251$ for atomless offers. Bubna and
Chiplunkar \cite{bc} raised the guarantee to $0.7258$. These bounds
already distinguish order selection from the model with a uniformly
random order unknown to the player, for which Giambartolomei,
Mallmann-Trenn, and Saona \cite{separation} give an upper bound of
$0.7235$ (see~\cite{secretary} for the sharp ratio). Peng and Tang \cite[Proposition 4.1 and Theorem 6.1]{pt}
subsequently achieved the selection identity of
Section~\ref{qualifying} with a guaranteed fraction $g=0.74500001$
for atomless offers. Their construction and ours allow a separate
threshold for each offer. Here the qualifying fractions
grow linearly until they reach one, and we choose their slopes
jointly to make the inspection measures feasible.

The classical equation for $\ga$ is
\[
 \int_0^1\frac{\dd u}{\ga^{-1}-1+u(1-\log u)}=1 .
\]

\begin{theorem}\label{main}
For every family of $n\ge1$ independent nonnegative offers with
$0<M<\infty$,
\begin{equation}\label{result}
 \frac VM\ge\ga+\frac{3\cdot10^{-8}}n .
\end{equation}
In particular,
\[
 \inf_{n,\,X_1,\ldots,X_n}\frac VM
 = \inf_{n,\,X_1,\ldots,X_n\ \mathrm{i.i.d.}}\frac VM
 = \ga ,
\]
where both infima are over families as above and the second
also requires identical laws.
\end{theorem}

\pdfbookmark[2]{How the proof works}{proof-outline}
\subsection*{How the proof works}

We seek the IID guarantee for unequal laws. Suppose first
that the offers have positive densities. Following Peng and Tang,
we ask that, given its value, each offer be taken a prescribed
fraction as often as it is the largest. Averaging gives us that
fraction of the expected maximum
(Section~\ref{qualifying}).

We draw inspection times independently in advance and take the
first offer above its own falling threshold. A late inspection
often goes to waste because we have stopped already. Once we allow
for these missed inspections, the probabilities we need to assign
to an offer's possible inspection times can add up to more than
one (Section~\ref{arrivalsection}). We call the sum its \emph{load}.
Rescaling can cost the offer its share.

Let the fraction of each offer's law above its threshold grow
at a constant rate until it reaches one. Call that rate the
offer's \emph{speed}. Among inspections we reach at a given time,
an offer with twice the speed is twice as likely to be accepted.
Thus the distribution of the stopping time gives the expected
number of inspections we reach, weighted by speed. Allowing for missed
inspections gives a bound on the average load with those weights
(Section~\ref{arrivalsection}).

Our idea is to choose the speeds jointly so that this average
is arbitrarily close to the \emph{largest} load. We aim first
for the IID constant and assign nearly all the weight to
offers whose loads at that target are close to the largest.
Changing one speed changes the competition for all the others,
so this choice requires a fixed point (Lemma~\ref{fp}).

If one speed dominates, even the most heavily loaded offer faces
so little competition that its load stays below one
(Section~\ref{ranges}). Otherwise we bound the average.
With many small speeds the load can approach one even for IID
offers, so we subtract the limit exactly before estimating the
difference (Section~\ref{smallclock}). At intermediate speeds
we can sharpen the bound by giving a fastest offer extra weight
(Sections~\ref{biganalytic}--\ref{partitiondp}).

The estimates, with the numerical bounds of Appendix~\ref{appendix},
leave room to raise the target by the amount in~\eqref{result}.
Some fixed order achieves at least the expected reward of this randomized schedule
(Lemma~\ref{arrival}). Section~\ref{finish} extends the argument
from positive densities to general laws. The IID examples in
Section~\ref{iid} show that no larger constant works for all horizons.

The accompanying Lean~4 formalization covers all numbered results,
including the certificate checks (see \href{https://github.com/NavneelSinghal/prophet-inequalities/blob/main/lean/THEOREMS.md#free-order}{\texttt{lean/THEOREMS.md}}).

\section{Arrival times, loads, and the choice of speeds}\label{clocks}

\subsection{Winning and qualifying}\label{qualifying}
Until Section~\ref{finish} we assume that $n\ge2$ and that
the laws are absolutely continuous with positive densities
on $(0,\infty)$. The largest offer,
which we call the \emph{winner}, is almost surely unique.
For a target $g\in(0,1)$ our requirement is that,
for each $i$ and almost every $x$ under the law of $X_i$,
\[
 \Prob(\text{take }i\mid X_i=x)=g\,\Prob(i\text{ wins}\mid X_i=x).
\]
Multiplying by $x$, integrating, and summing over $i$ then
gives expected reward $gM$.

We number quantiles from the top, so that
for an offer $X_i$ with distribution function $F_i$ the
quantile of the realized offer and the value at quantile
$p$ are, respectively,
\[
 p_i=1-F_i(X_i),\qquad x_i(p)=F_i^{-1}(1-p),\quad 0<p<1 .
\]
The $p_i$ are independent uniforms on $[0,1]$. We shall
need both the chance of winning \emph{at} a given quantile
and the chance of winning \emph{with} a quantile in $[0,b]$,
\[
 \pi_i(p)=\Prob(i\text{ wins}\mid p_i=p)
   =\prod_{j\ne i}F_j(x_i(p)),\qquad
 C_i(b)=\int_0^b\pi_i(p)\dd p .
\]
Indeed, label $i$ wins if each rival falls below $x_i(p)$, up to
ties of probability zero. The product gives a continuous version
of $\pi_i$ that decreases strictly from $1$ to $0$ as $p$ runs
from $0$ to $1$. We use these endpoint values and set $\pi_i(p)=0$
for $p>1$, so $C_i(b)=\Prob(i\text{ wins},\,p_i\le b)$ for all $b\ge0$.

A label \emph{qualifies} at a cutoff $b_i$ if $p_i\le b_i$.
The winner is almost surely unique, so it qualifies with probability
$\sum_i C_i(b_i)$. This is at most the probability that some label
qualifies. Independence gives
\begin{equation}\label{border}
 \sum_i C_i(b_i)\le 1-\prod_i(1-b_i)_+\qquad (b_i\ge0),
 \qquad u_+=\max(u,0).
\end{equation}

We retain Peng and Tang's selection identity and their prescription
for the inspection times once the thresholds are given.
Our choice of thresholds is joint. Measure the size of each
acceptance region in probability under that offer's own law.
At time $r$ we admit the top $\min(\alpha_i r,1)$ fraction
of the law of $X_i$. Thus each label has just one parameter,
its speed $\alpha_i>0$, and we normalize the speeds to sum
to one. The reason for leaving these parameters free is a
constraint on the inspection times.

As the cutoffs $b_i=\alpha_i r$ increase, let
\[
 \phi_i(r)=\pi_i(\alpha_i r),\qquad C(r)=\sum_i C_i(\alpha_i r).
\]
If we tested all
offers at time $r$, the probability that the largest would
qualify is $C(r)$. In the stopping rule we test each offer
only at its own arrival.

\subsection{Deriving the arrival measures}\label{arrivalsection}
Our rule takes the first offer that qualifies on arrival.
For a prescribed fraction $0<g<1$, we seek independent
arrival times, drawn independently of the offers, that give
each offer its share of the winning probability. Since every
value of $X_i$ qualifies by time $1/\alpha_i$, we look for
an atomless measure $\dd G_i$ on $[0,1/\alpha_i]$, with any
remaining probability at $+\infty$ (we skip that offer).

Consider two IID offers of speed $1/2$. Conditional on its
upper quantile $p$, offer $i$ beats its rival $j$ with probability
$1-p$ and qualifies from time $2p$ onwards. If $S_j(u)$ is the
probability that $j$ has made no qualifying arrival by $u$, the
desired selection probability for $i$ requires
\[
  \int_{2p}^2 S_j(u)\,\dd G_i(u)=g(1-p).
\]
Thus the weighted measure $S_j(u)\,\dd G_i(u)$ has constant
density $g/2$ on $[0,2]$. The later we inspect $i$, the less likely we are
to reach it, and the more mass we must assign to its inspection.

For a fixed $i$, let $R_i$ be the first time the largest of its
rivals clears the threshold for $i$. If $X_i=x$ begins to qualify
at time $r$, then $i$ wins exactly when $R_i>r$, up to ties.
The law of $R_i$ prescribes how much inspection probability
must \emph{reach} $i$. We require
\[
 \Prob(\text{reach a finite inspection of $i$ at or after $r$})
       =g\,\Prob(R_i>r).
\]
For a given threshold the right side depends only on the rivals'
laws. The schedule must also allow for earlier stops.

\begin{figure}[htbp]
\centering
\begin{tikzpicture}[x=2.02cm,y=2.36cm,font=\small]
 \draw[->] (0,0)--(3.26,0) node[right] {$u$};
 \draw[->] (0,0)--(0,1.2) node[above right] {qualifying fraction};
 \draw[gray,dashed] (0,.5) node[left,black] {$p=\tfrac12$} --(3,.5);
 \draw[thin,gray,densely dotted] (.75,0)--(.75,.5) (1.5,0)--(1.5,1);
 \draw[ink,very thick] (0,0)--(1.5,1)--(3,1);
 \draw[accent,very thick,dashed] (0,0)--(3,1);
 \node[ink,above left] at (1.3,.84) {$\alpha_1=\tfrac23$};
 \node[accent,below right] at (1.96,.48) {$\alpha_2=\tfrac13$};
 \fill[ink] (.75,.5) circle (1.65pt);
 \fill[accent] (1.5,.5) circle (1.65pt);
 \node[left] at (0,1) {$1$};
 \foreach \xx/\lab in {0/0,.75/{3/4},1.5/{3/2},3/3}{
   \draw (\xx,0)--(\xx,-.025) node[below] {$\lab$};}
 \begin{scope}[xshift=8cm,x=1.78cm]
 \node[anchor=west] at (0,1.2) {arrival times that qualify};
 \draw[->] (0,0)--(3.23,0) node[right] {$u$};
 \draw[gray,densely dotted] (.75,0)--(.75,.85) (1.5,0)--(1.5,.85) (3,0)--(3,.45);
 \foreach \xx/\lab in {0/0,.75/{3/4},1.5/{3/2},3/3}{
   \draw (\xx,0)--(\xx,-.025) node[below] {$\lab$};}
 \draw[gray,thin] (0,.85)node[left,ink] {label $1$}--(.75,.85)
                (0,.45)node[left,accent] {label $2$}--(1.5,.45);
 \draw[line width=2pt,ink] (.75,.85)--(1.5,.85);
 \draw[line width=2pt,accent] (1.5,.45)--(3,.45);
 \foreach \xx in {.75,1.5}{\fill[ink] (\xx,.85) circle(2pt);}
 \foreach \xx in {1.5,3}{\fill[accent] (\xx,.45) circle(2pt);}
 \end{scope}
\end{tikzpicture}
\caption{Two labels at the same upper quantile $p=1/2$. The
qualifying fraction $\min(\alpha_i u,1)$ reaches $p$ at $u=p/\alpha_i$
(left). The intervals on the right end at $1/\alpha_i$, the last
possible finite arrival time. A label inspected in its interval
is selected if no rival has already arrived and qualified.}
\label{fig:arrival}
\end{figure}
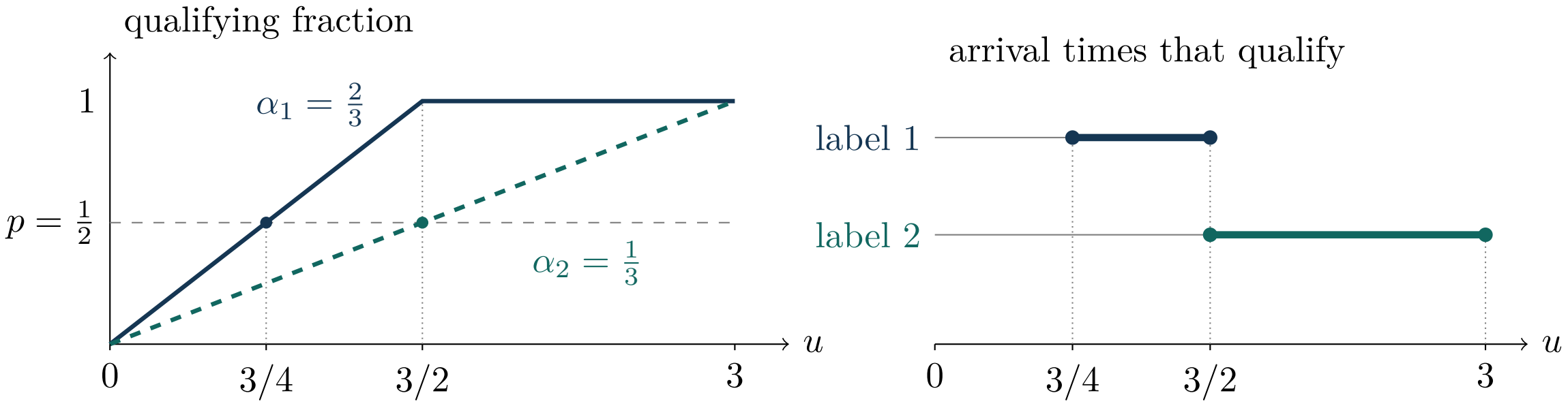

For general laws and speeds, write $S_i(r)$ for the probability
that $i$ has made no qualifying arrival by $r$, and
$S(r)=\prod_j S_j(r)$ for the probability that none has.
We can read the region in Figure~\ref{fig:arrival} in either
direction. At a given time $r$ in the support of
$\dd G_i$, a fraction $\alpha_i r$ of its values qualify.
For a given quantile $p=\alpha_i r$, every finite arrival
from $r$ onwards qualifies. Hence
\[
 -\dd S_i(r)=\alpha_i r\,\dd G_i(r),\qquad
 \int_r^\infty\prod_{j\ne i}S_j(u)\dd G_i(u)=g\phi_i(r).
\]
In particular $-\dd\phi_i$ is the law of the time
\[
 R_i=\frac{1-F_i(\max_{j\ne i} X_j)}{\alpha_i}.
\]
Indeed, $\phi_i(r)$ is the probability that all rivals fall
below the value at upper quantile $\alpha_i r$ of $X_i$.
Thus the second equation specifies the inspection measure
after discounting inspections preempted by a rival.

\paragraph{The time of stopping.}
To recover the inspection measures we need the probability
of reaching each time. It is already determined by the
selection requirement, before we solve for a single $G_i$.

Suppose $p_i=p\le\alpha_i r$. The chance of taking $i$ at
\emph{any} time must be $g\pi_i(p)$. The chance of taking it
\emph{after} $r$ is the same for every such $p$, since the
offer then qualifies regardless of its precise value. By the
second equation this chance is $g\phi_i(r)$. The difference
gives the conditional probability of taking $i$ by $r$.

Now $\pi_i(p)-\phi_i(r)$ has a meaning in the original sample.
For $0<\alpha_i r<1$, it is the probability that the largest
rival lies between $x_i(\alpha_i r)$ and $x_i(p)$. In that
event $i$ wins and the second largest value also clears
\emph{the winner's threshold}. Use threshold zero once
$\alpha_i r\ge1$, and $+\infty$ at $r=0$.

Let $T_i(r)$ be the probability that $i$ wins and the two largest
values both clear the threshold for $i$. Averaging over $p$ shows
that the probability of stopping at $i$ by $r$ must be $gT_i(r)$,
where
\begin{align}
 T_i(r)&=\int_0^{\min(\alpha_i r,1)}[\pi_i(p)-\phi_i(r)]\dd p
       = C_i(\alpha_i r)-\alpha_i r\phi_i(r),\nonumber\\
 T(r)&=\sum_i T_i(r)=C(r)-rC'(r).
 \label{T}
\end{align}
Thus $C$ tests the largest value and $T$ tests the second
largest against the same threshold. In particular, the required
probability of still waiting is
\[
              S(r)=1-gT(r)\ge1-g>0 .
\]

To recover the individual arrival laws, note that a stop at
$i$ requires a qualifying arrival of $i$ and no earlier
qualifying arrival of any rival. In Lebesgue--Stieltjes notation,
\[
 -\Bigl(\prod_{j\ne i}S_j\Bigr)\dd S_i=g\,\dd T_i,\qquad
 \dd T_i(r)=\alpha_i r(-\dd\phi_i(r)).
\]
For the second identity, integrate $\alpha_i u$ against
$-\dd\phi_i(u)$ up to $r$. Write $\alpha_i u$ as the length
of $0<p<\alpha_i u$. Integrating first in $u$ gives
$\phi_i(p/\alpha_i)-\phi_i(r)$ for each $0<p<\alpha_i r$,
which recovers $T_i(r)$ in \eqref{T}.
Equivalently, differentiating the selection tail gives
$(\prod_{j\ne i}S_j)\dd G_i=g(-\dd\phi_i)$ and multiplying
by $\alpha_i r$ counts exactly the arrivals that qualify.
Summing over $i$ recovers $-\dd S=g\,\dd T$ by the product rule.

Since $\pi_i$ is strictly decreasing, $-\dd\phi_i$ gives positive
mass to every interval of positive length in $[0,1/\alpha_i]$.
Thus $T_i$ increases continuously and strictly from zero to
$C_i(1)=\Prob(i\text{ wins})$ on this interval and is constant
thereafter. In particular, $T$ increases strictly until it reaches
one at $\max_i 1/\alpha_i$. We will use the bounds and normalization
\begin{equation}\label{norm}
 0\le T(r)\le C(r)\le\min(r,1),\qquad
 \int_0^\infty\frac{\dd T_i(r)}r=\alpha_i.
\end{equation}
Indeed, \eqref{T} gives $0\le T\le C$, and the union bound gives
$C(r)\le\sum_i\alpha_i r=r$. For the integral, division of
$\dd T_i=\alpha_i r(-\dd\phi_i)$ by $r$ recovers $\alpha_i$
times a probability measure, since $-\dd\phi_i$ has no atom at zero.

Divide the probability of stopping at $i$ by the probability of
still waiting. All rival factors cancel. With $P_g(t)=g/(1-gt)$
for $0<g<1$ and $0\le t\le1$, this gives
\[
          -\dd\log S_i=\frac{g\,\dd T_i}{1-gT}=P_g(T)\dd T_i.
\]
The initial conditions $S_i(0)=1$ now give
\[
 H_i(r)=\int_0^r P_g(T(u))\dd T_i(u),\qquad S_i(r)=\ee^{-H_i(r)}.
\]
To check that these functions have the required product, use the
following change of variables. For continuous nondecreasing $A$
with $A(0)=0$,
\[
 \int_0^r f(A(u))\dd A(u)=\int_0^{A(r)} f(v)\dd v
\]
for continuous $f$. Indeed, for $0\le v\le A(r)$, the set of
$u\in[0,r]$ with $A(u)\le v$ has $\dd A$-mass $v$, even when
$A$ has flat intervals. Taking $A=T$ gives
$\sum_i H_i=\int_0^{T} P_g(v)\dd v=-\log(1-gT)$, so
$\prod_i S_i=1-gT$. We now know the correction for preemption
at every time. With the expectation taken over $R_i$ alone,
\begin{equation}\label{loads}
 \dd G_i=\frac{g(-\dd\phi_i)}{\prod_{j\ne i}S_j}
    =P_g(T)S_i(-\dd\phi_i),\qquad
 L_i=G_i([0,\infty))=g\,\E\!\left[\frac1{\prod_{j\ne i}S_j(R_i)}\right].
\end{equation}
We call the total mass $L_i$ the \emph{load} on $i$.
These are candidate measures for \emph{any} speeds. Only after
checking $L_i\le1$ for all $i$ may we interpret the $S_j$ as
survival probabilities for independent arrivals.

\begin{lemma}[Arrival identity {\cite[Section 2]{pt}}]\label{arrival}
If $L_i\le1$ for every label, then $V\ge gM$.
\end{lemma}
\begin{proof}
Before observing the offers, draw the arrival times independently
from \eqref{loads}, skipping label $i$ with probability $1-L_i$.
For a skipped label we can equally well record time $-1$ in
place of $+\infty$.
Inspect in increasing time order, breaking ties by label.
Reject all skipped labels and take the first remaining offer
that qualifies.

The probability that label $i$ has made a qualifying arrival by $r$ is
\[
 \int_0^r\alpha_i u\dd G_i(u)
 =\int_0^r\ee^{-H_i(u)}\dd H_i(u)
 =1-S_i(r).
\]
Count the reward from $i$ only when it qualifies and no rival
qualifies at or before its arrival. This can only underestimate
the reward, since in a tie for first place we count nothing.
Given $p_i=p$, the offer qualifies for $r\ge p/\alpha_i$.
By independence, the probability that no rival has qualified
by $r$ is $\prod_{j\ne i}S_j(r)=(1-gT(r))/S_i(r)$.
The conditional contribution of $i$ is therefore
\[
 x_i(p)\int_{p/\alpha_i}^\infty\frac{1-gT(r)}{S_i(r)}\dd G_i(r)
 =g x_i(p)\int_{p/\alpha_i}^\infty(-\mathrm d\phi_i(r))
 =g x_i(p)\pi_i(p).
\]
Summing these contributions gives an expected reward of at least
\[
 g\sum_i\int_0^1 x_i(p)\pi_i(p)\dd p
 =g\sum_i\E[X_i\one_{\{X_i=\max_j X_j\}}]\ge gM,
\]
since the sum counts every offer attaining the maximum.

Conditional on the arrival times, the permutation and
stopping rule are fixed and the offers retain their original joint
law. The conditional expected reward is at most $V$, so $gM\le V$.
Some fixed order does at least as well as this average.
\end{proof}

\paragraph{The constraint on the mass.}
The measures in \eqref{loads} have no free normalizing
constants. Reducing the mass assigned to a label also
makes it easier to reach its rivals, and these two changes
need not compensate even under perfect symmetry.

Return to the two IID offers of speed $1/2$. The smaller
quantile wins, so the winner qualifies whenever either offer
qualifies. For $0\le r\le2$ this gives
\[
 \phi_i(r)=1-r/2,\qquad C(r)=r-r^2/4,\qquad T(r)=r^2/4 .
\]
Symmetry gives \(S_i(r)=\sqrt{1-gr^2/4}\), so \eqref{loads} prescribes
\[
 \mathrm dG_i(r)=\frac{g}{2\sqrt{1-gr^2/4}}\dd r,\qquad
 L_i=\int_0^1\frac{g}{\sqrt{1-gu^2}}\dd u
     =\sqrt g\,\arcsin(\sqrt g).
\]
At $g=\ga$, each load is about $0.900$ and we skip each offer
with probability about $0.100$. But as $g$ increases to one,
the common load $L$ tends to $\pi/2>1$.

For $L>1$, dividing both measures by $L$ changes the chance of
reaching either offer. Indeed, $1-S_j(r)=\int_0^r(u/2)\dd G_j(u)$
is divided by $L$, so the new survival probability is
$1-(1-S_j(r))/L$. Consider the highest offers. At $p=0$ the
new selection probability minus $g$ is
\[
 \int_0^2\left(1-\frac1L+\frac{S_j(r)}L\right)
       \frac{\dd G_i(r)}L-g
 =\frac{L-1}{L^2}\bigl[L-g(L+1)\bigr]<0 .
\]
Here $\int S_j\,\dd G_i=g$, and the integral for $L$ gives
$L\le g\pi/2<2g<g(L+1)$. By continuity the shortfall persists
on an interval. Thus even a lower bound on the conditional
selection probability can be lost on rescaling. To use
Lemma~\ref{arrival} we must choose speeds that keep the
masses within their limits to begin with.

\paragraph{The limiting load for equal speeds.}
For IID offers with $\alpha_i=1/n$, the formulas on $0\le r\le n$ become
\[
 \phi_i(r)=(1-r/n)^{n-1},\qquad C(r)=1-(1-r/n)^n,\qquad
 T(r)=C(r)-r\phi_i(r).
\]
All labels have the same threshold. Thus $C$ counts the event
that at least one offer qualifies, $r\phi_i(r)$ that exactly
one qualifies, and $T$ that at least two qualify. The number
qualifying has the binomial law with parameters $n$ and $r/n$,
so $T(r)$ tends to the probability $t_0(r)=1-(1+r)\ee^{-r}$
that a Poisson variable of mean $r$ is at least two.
By symmetry,
$S_i(r)=(1-gT(r))^{1/n}\to1$. Finally, $-\dd\phi_i$ has density
$(1-1/n)(1-r/n)^{n-2}$ on $(0,n)$ and zero beyond $n$. This
density converges to $\ee^{-r}$ and for $n\ge4$ is bounded by
$\ee^{-(n-2)r/n}\le\ee^{-r/2}$. Consequently the load integrand
in \eqref{loads} converges to $\ee^{-r}P_g(t_0(r))$ and is bounded
by $P_g(1)\ee^{-r/2}$. Dominated convergence gives
\begin{equation}\label{rootdef}
 L_i\longrightarrow J(g)=\int_0^\infty\ee^{-r}P_g(t_0(r))\dd r .
\end{equation}
The substitution $u=\ee^{-r}$ in the classical equation
\cite{kertz,correa} gives $J(\ga)=1$. For $0<g<g'<1$ and $0\le t\le1$,
the difference $P_{g'}(t)-P_g(t)$ is at least $g'-g$, so
$J(g')-J(g)\ge g'-g>0$. Continuity follows by dominated convergence,
since $\ee^{-r}b/(1-b)$ bounds the integrand for $0<g\le b<1$.
Appendix~\ref{root} proves $J(0.74544032)<1<J(0.74544034)$,
locating the unique root.

With unequal laws, the second largest value may clear the
winner's threshold even though it fails its own test, or
conversely. We shall use \eqref{border} to control $C$ and
then recover information about $T$ from \eqref{T}.

\subsection{Choosing speeds by a fixed point}
The linear growth of the acceptance regions gives the speeds
a second use. When we add the probabilities of stopping at
different labels, the qualifying fraction $\alpha_i r$ at
time $r$ supplies exactly the weight $\alpha_i$, apart from
the common factor $r$. This gives us access to the average
$\sum_i\alpha_i L_i$. Yet we have to bound \emph{every} $L_i$.

For the average load the identity
$\alpha_i(-\dd\phi_i)=\dd T_i/r$ gives us a common measure
after summation. For instance, replacing $S_i$ by one in
\eqref{loads} gives
\[
        \sum_i\alpha_i L_i\le\int_0^\infty P_g(T)\,\frac{\dd T}r .
\]
We shall need a refinement of this bound. For now suppose
we can control the average uniformly in the speeds. To
make it close to the largest load we might try putting
all the weight on a label of largest load. This would
leave its rivals with zero speeds, and the choice would
be discontinuous at ties.

We can give every label positive weight and still make the
weight of $i$ negligible compared with that of $j$ whenever
$L_i$ falls appreciably below $L_j$. Give them relative weights
$\exp(k(L_i-L_j))$ and look for speeds unchanged by this update.

\begin{lemma}[Choice of speeds]\label{fp}
For $0<g<1$ and $\delta>0$, there are positive speeds summing
to one such that
\begin{equation}\label{ordered}
 L_{\max}-\sum_i\alpha_i L_i\le\delta,\qquad
 L_i\le L_j\quad\Longleftrightarrow\quad \alpha_i\le\alpha_j,
 \qquad L_{\max}=\max_i L_i .
\end{equation}
For these speeds, let $\lambda_i>0$ satisfy $\lambda_i\le\lambda_j$
whenever $\alpha_i<\alpha_j$. Then
\begin{equation}\label{reweight}
 L_{\max}-1\le\delta+
 \frac{\sum_i\alpha_i \lambda_i(L_i-1)}{\sum_i\alpha_i \lambda_i}.
\end{equation}
\end{lemma}
\begin{proof}
By \eqref{loads}, $0\le L_i\le P_g(1)$ since $S_i\le1$ and
$-\dd\phi_i$ has mass one. We first show that each load depends
continuously on the speeds in the open simplex. The measure
$-\dd\phi_i$ changes with the speeds, but in the coordinate
$p=\alpha_i r$ it is always the same probability measure
$-\dd\pi_i$. In this coordinate the limits of integration are
independent of the speeds,
\begin{align*}
 H_i(p/\alpha_i)&=\int_0^p P_g(T(v/\alpha_i))\,v\,(-\dd\pi_i(v)),\\
 L_i&=\int_0^1 P_g(T(p/\alpha_i))\ee^{-H_i(p/\alpha_i)}\,(-\dd\pi_i(p)).
\end{align*}
For fixed $v$, \eqref{T} expresses $T(v/\alpha_i)$ in terms of
the continuous functions $C_j$ and $\pi_j$ at $\alpha_j v/\alpha_i$.
Both integrands lie between zero and $P_g(1)$. Dominated convergence
therefore gives continuity first of $H_i(p/\alpha_i)$ for each
$p\in[0,1]$ and then of $L_i$.

For each $k>0$ the update is therefore a continuous map
\[
 \alpha\longmapsto
 \left(\frac{\exp(kL_i(g,\alpha))}
 {\sum_j\exp(kL_j(g,\alpha))}\right)_{i=1}^n.
\]
The image stays away from the boundary, since every coordinate
is at least $\eta=\exp(-kP_g(1))/n$. Thus we can apply Brouwer's
theorem even though the loads have been defined only for positive
speeds. On the cube $[0,1]^n$, replace $x_i$ by $\max(x_i,\eta)$,
normalize to get a probability vector, and apply the displayed
map. At a fixed point the preliminary operations have no effect.
The exponential is strictly increasing, so the speeds have the
same order as the loads, including ties.

At any such fixed point, take a label $j$ of maximal load. The
inequality $t\le\ee^t$ and the fixed point equations give
\[
 \alpha_i k(L_j-L_i)
 \le\alpha_i\ee^{k(L_j-L_i)}=\alpha_j\le1 .
\]
Summing over $i$ bounds the gap between the maximum and the mean
by $n/k$. Thus the fastest offers have the largest loads, and
the weighted average comes arbitrarily close to the largest load
as $k$ increases. Taking $k=n/\delta$ proves \eqref{ordered}.

Regard $\alpha$ as a probability distribution on labels. The
change in the mean on reweighting, multiplied by
$\sum_i\alpha_i\lambda_i$, is the covariance of the load and
the multiplier under this distribution,
\[
 \sum_i\alpha_i \lambda_i L_i-
 \left(\sum_i\alpha_i \lambda_i\right)\left(\sum_i\alpha_i L_i\right)
 =\frac12\sum_{i,j}\alpha_i\alpha_j(\lambda_i-\lambda_j)(L_i-L_j)\ge0 .
\]
The two differences cannot have opposite signs by \eqref{ordered}.
For equal speeds the load difference vanishes, so we may use
different multipliers even in a tie. Dividing by
$\sum_i\alpha_i\lambda_i$ and applying \eqref{ordered} proves
\eqref{reweight}.
\end{proof}

The second weighting in \eqref{reweight} can only increase
the mean load. Its advantage is in the estimate. By separating
the effect of earlier stops we shall obtain a deduction depending
only on the speeds, even after bounding the unknown arrival laws.

\subsection{The three ranges of speeds}\label{ranges}
At $g=\ga$ we seek a margin below one for $L_{\max}$ large enough
to allow the increase in $g$ required by Theorem~\ref{main}.
The choice of estimate depends on two quantities,
\[
 d=\max_i\alpha_i,\qquad q=\sum_i\alpha_i^2,\qquad
 \frac1n\le q,\quad d^2\le q\le d.
\]
Indeed, $\sum_i(n\alpha_i-1)^2=n^2q-n\ge0$. Keeping the largest term gives
$q\ge d^2$, and summing $\alpha_i^2\le d\alpha_i$ gives $q\le d$.

\paragraph{One speed is at least $0.802$.}
Take a fastest label $i$, so that $L_i=L_{\max}$ at the fixed
point. By the time $i$ admits a fraction $p$ of its values,
its rivals admit fractions totaling at most $(1-d)p/d$.
We want the same small factor in the excess $L_i-g$ due to
preemption.

The mass of stops attributed to $i$ by time $r$ is $gT_i(r)$.
Thus at least this much mass must qualify at $i$, since some
qualifying inspections may never be reached. This inequality
holds even for the candidate measures, before feasibility is
known. Indeed,
\[
 H_i(r)\ge\int_0^r P_g(T_i)\dd T_i=-\log(1-gT_i(r)),
 \qquad S_i(r)\le 1-gT_i(r).
\]
It follows that
\[
 P_g(T)S_i-g\le\frac{g^2(T-T_i)}{1-gT}.
\]
At $r=p/d$ the numerator contains only the rivals' terms,
$T-T_i\le\sum_{j\ne i}\alpha_j r=(1-d)p/d$. In the denominator
we retain just the contribution of $i$ to $rC'$ in
$T=C-rC'\le1-p\pi_i(p)$. Thus, by \eqref{loads},
\begin{align*}
 L_i-g
&\le g^2\frac{1-d}{d}
  \int_0^1\frac{p}{1-g+gp \pi_i(p)}\,(-\mathrm d\pi_i(p))\\
&\le g^2\frac{1-d}{d}
  \int_0^1\frac{\dd y}{1-g+gy}
=g\frac{1-d}{d}\log\frac{1}{1-g}.
\end{align*}
For the second inequality, $p/(1-g+gpy)$ increases with $p$ for
fixed $y$, so we may bound it by its value at $1$ and then
substitute $y=\pi_i(p)$. With the elementary bounds $g<0.7456$
and $-\log(1-g)<1.37$ from Appendix~\ref{root}, taking $d=0.8$
would give an upper bound just above one. At $d\ge0.802$ we have
\[
 L_{\max}\le g\left(1+\frac{1-d}{d}\log\frac1{1-g}\right)
 <0.7456\left(1+\frac{0.198}{0.802}\,1.37\right)<0.998 .
\]

\paragraph{The two remaining estimates.}
Thus when one speed dominates, the fastest offer's load alone
settles the question. When $d\le0.802$ we bound the numerator
$\sum_i\alpha_i\lambda_i(L_i-1)$ in \eqref{reweight}.
The multipliers are ours to choose.

For unequal laws we still have a Poisson approximation when
the speeds are small. Indeed, for fixed $r$, as $q\to0$,
\[
 \Prob(\text{some offer qualifies at }r)
 =1-\prod_i(1-\alpha_i r)_+=1-\ee^{-r}+O_r(q).
\]
Unfortunately, the largest offer can fail to qualify even
when a smaller one qualifies. All we have here is an upper
bound on the probability that the winner qualifies, and we
need information about the \emph{second} largest offer.
We recover it from the tangents to the probability curve
for the winner. The comparison must keep track of two effects
of order $q$. Counting all offers as possible competitors
can put our estimate above the limiting load. Excluding
each offer from its own competition saves enough to come
out strictly below one (Section~\ref{smallclock}).

When $q\le0.01$ every speed is at most $0.1$. We call these
speeds \emph{dispersed}. Taking $\lambda_i=(1-\kappa\alpha_i)^{-1}$
adds $\kappa\alpha_i^2/(1-\kappa\alpha_i)$ to the weight of $i$.
The total change is of order $q$, the scale of the margin we seek.
The numerical choice $\kappa=1.45$ lets the saving just outweigh
the extra term. See the sensitivity calculation at the end of
Section~\ref{smallclock}.

For $q\ge0.01$ we have $d\ge q$, so a fastest label carries at
least one percent of the weight. We estimate its contribution
separately and reduce the rest to an integral of one nonincreasing
function. On each rectangle of fastest speeds and sums of the
remaining squared speeds we choose the parameters afresh and
bound the integral by a finite recursion
(Sections~\ref{biganalytic} and~\ref{partitiondp}).
Both the dispersed and intermediate estimates hold at $g=\ga$
for arbitrary positive speeds summing to one. Only the passage
to $L_{\max}$ in Section~\ref{finish} needs a fixed point.

\section{A relative bound for dispersed speeds}\label{smallclock}
\begin{prop}[Dispersed speeds]\label{smallclockprop}
If $q\le 0.01$, then
\begin{equation}\label{casesmall}
 \sum_i \frac{\alpha_i(L_i-1)}{1-1.45\alpha_i}<-10^{-4}q .
\end{equation}
\end{prop}

The first of the two estimates still to be proved concerns
the case in which no label accounts for much of the total
speed. In the notation of Proposition~\ref{smallclockprop},
\[
 q\le 0.01,\qquad d\le\sqrt q\le d_*:=0.1,\qquad
 g=\ga,\qquad P=P_g,\qquad \kappa=1.45 .
\]
The desired margin $10^{-4}q$ can be arbitrarily small. A fixed
rounding error in $J(g)$ could exceed the entire margin. We will
subtract $J(g)=1$ exactly and divide the difference by $q$ before
estimating it numerically.

\subsection{Separating the mean from the individual corrections}
Recall the estimate of the average that led to the choice of
speeds. When we count \emph{all} offers as competitors of $i$,
even $i$ itself, the denominator $\prod_{j\ne i}S_j$ in
\eqref{loads} drops to $1-gT$. The resulting overestimate
of $\alpha_i L_i$ and its sum over labels are
\[
 U_i=\int_0^\infty\frac{\dd H_i}r,\qquad
 U=\sum_i U_i=\int_0^\infty P(T(r))\frac{\dd T(r)}r .
\]
We have used $\dd H_i=P(T)\alpha_i r(-\dd\phi_i)$. Thus $U$
depends only on the distribution $T$ of the time at which the
second largest value clears the winner's threshold. In the
equal-speed IID case it tends to $J(g)=1$ by the domination
in Section~\ref{arrivalsection}.

An offer cannot prevent its own inspection. With
$\eta_i=1-S_i$ we recover exactly
\[
  \alpha_i L_i=U_i-\int_0^\infty \eta_i\,\frac{\dd H_i}r.
\]
Multiplying by $1/(1-\gamma_i)$, where $\gamma_i=\kappa\alpha_i$,
magnifies both the saving and $U_i-\alpha_i$. Split this last
difference into the contribution of earlier stops and a fixed
deduction. The latter acquires an extra factor proportional to
$\alpha_i$, so its sum will involve $q$.
By $(1-gT)\dd H_i=g\dd T_i$ and \eqref{norm},
\[
 \int_0^\infty\frac{\dd H_i}r-\alpha_i
 =g\int_0^\infty T\frac{\dd H_i}r-(1-g)\alpha_i.
\]
Consequently
\[
 \begin{aligned}
 \frac{\alpha_i(L_i-1)}{1-\gamma_i}
 &=U_i-\alpha_i+\frac{\gamma_i(U_i-\alpha_i)-\int\eta_i\,\dd H_i/r}{1-\gamma_i}\\
 &=U_i-\alpha_i+
 \frac{\displaystyle\int(g\gamma_iT-\eta_i)\,\frac{\dd H_i}{r}-\gamma_i(1-g)\alpha_i}{1-\gamma_i}.
 \end{aligned}
\]
The terms $U_i-\alpha_i$ sum to $U-1$. Thus
\begin{align}
 \sum_i \frac{\alpha_i(L_i-1)}{1-\gamma_i}
 &=U-1+\sum_i\frac{\Xi_i-\gamma_i\alpha_i(1-g)}{1-\gamma_i},\nonumber\\
 \Xi_i&=\int_0^\infty (g\gamma_iT(r)-\eta_i(r))\frac{\dd H_i(r)}r .
 \label{tiltsmall}
\end{align}
In $\Xi_i$ the extra term $g\gamma_i T$ from earlier stops
is offset by $\eta_i$ because $i$ cannot preempt itself.
The integrand is positive only for $T>u=\eta_i/(g\gamma_i)$,
and an early excess matters more because of the factor $1/r$.

In fact, writing $b_i=g\gamma_i$ and using
$\dd\eta_i=(1-\eta_i)\dd H_i$ gives
\[
 (g\gamma_i T-\eta_i)\frac{\dd H_i}r
    =\frac{b_i^2}{1-b_i u}\,\frac{T(r)-u}{r}\,\dd u .
\]
For an upper bound maximize $(T(r)-u)/r$ separately at each
$u$, even if the maximizing times are inconsistent. For
$u>1$ we simply discard the nonpositive contribution. Define
\[
 W(u)=\sup_{z>0}\frac{T(z)-u}{z},\qquad
 B_0(y)=\int_0^1\frac{W(u)}{1-g\kappa yu}\dd u
 \quad (0\le y\le d_*).
\]
For $0\le u\le1$, we have $0\le W(u)\le1-u$. For the lower
bound, let $z\to\infty$. For the upper bound, use $T(z)\le z$
when $z\le1$ and $T(z)\le1$ when $z\ge1$. As in
Section~\ref{arrivalsection}, continuity of $\eta_i$ justifies
the substitution even across flat intervals. We obtain
\[
 \Xi_i\le b_i^2\int_0^{\min(1,\eta_i(\infty)/b_i)}
         \frac{W(u)}{1-b_i u}\dd u
 \le b_i^2 B_0(\alpha_i).
\]
The last step uses $W\ge0$ and $b_i<1$.

Both $(g\gamma_i)^2$ and $\gamma_i\alpha_i$ are proportional to
$\alpha_i^2$. Thus after substitution in \eqref{tiltsmall} and
division by $q$, the sum of the corrections is at most the weighted
average
\[
 \sum_i\frac{\alpha_i^2}{q}
  \frac{g^2\kappa^2 B_0(\alpha_i)-\kappa(1-g)}{1-\kappa\alpha_i}.
\]
It suffices to evaluate $B_0$ at the two endpoints of $[0,d_*]$.
Indeed, $1/(1-g\kappa yu)$ is convex in $y$ and $W\ge0$, so $B_0$
lies below its chord. At each endpoint the numerator is at most
the larger of the two endpoint ratios times the denominator.
This remains true throughout the interval, since the numerator
lies below its chord and the denominator is affine and positive. Hence
\begin{equation}\label{smallgoal}
 \frac1q\sum_i\frac{\alpha_i(L_i-1)}{1-\kappa\alpha_i}
 \le \frac{U-1}q+
 \max_{y\in\{0,d_*\}}\frac{g^2\kappa^2B_0(y)-\kappa(1-g)}{1-\kappa y}.
\end{equation}

The crude bound $W(u)\le1-u$ would give $B_0(0)\le1/2$.
At that value even the $y=0$ correction on the right is
positive. To do better we must use the fact that \emph{the same}
$T$ occurs in $U$ and $W$. We shall see that a large value
of $(T(z)-u)/z$ at an early time $z$ can cost us a whole
interval of contributions to the upper bound on $U$.

\subsection{Comparing the aggregate term with the IID limit}
The bound \eqref{border} concerns the probability $C$ that
the winner qualifies. We need the probability $T=C-rC'$
that the second largest value also clears the winner's
threshold. Differentiating the upper bound on $C$ would be
invalid. Instead, the integral defining $U$ allows us to
use slopes of lines lying above the whole graph of $C$.

Recall that $R_i$ is the time at which the largest rival
first clears the threshold for $i$. If we choose $i$ with
probability $\alpha_i$ and then sample $R_i$, the resulting
law $\mu$ turns $U$ into an expectation. Indeed,
\[
 \dd\mu=\sum_i\alpha_i(-\dd\phi_i),\qquad
 \dd T(r)=r\dd\mu(r),\qquad U=\int_0^\infty P(T(r))\dd\mu(r),
\]
since $\dd T_i=\alpha_i r(-\dd\phi_i)$. For $0<t<1$ let
$z_t$ be the time at which $T$ reaches $t$. Then
\[
 \mu\{r:T(r)>t\}=\mu((z_t,\infty))
   =\sum_i\alpha_i\phi_i(z_t)=C'(z_t).
\]
This last probability is the slope of the tangent to $C$
with intercept $t$, since $C(z_t)-z_t C'(z_t)=t$. In other
words, among all lines through $(0,t)$ lying above $C$,
we want the one of least slope. Raising the curve can
only increase this least slope.

For comparison with the IID limit write
\[
 C_0(r)=1-\ee^{-r},\qquad E_\alpha(r)=1-\prod_i(1-\alpha_i r)_+ .
\]
Both curves lie below $E_\alpha$, by \eqref{border} for $C$
and by $(1-\alpha_i r)_+\le\ee^{-\alpha_i r}$ and
$\sum_i\alpha_i=1$ for $C_0$. We need no pointwise ordering
of $C$ and $C_0$.

For either curve $F$, the least slope of a line through $(0,t)$
lying above its graph is
\[
 Q_F(t)=\sup_{z>0}\frac{F(z)-t}{z}.
\]
For $0<t<1$ the tangent at $z_t$ has equation
$w\mapsto t+wC'(z_t)$. It lies above $C$ because
$C'=\sum_i\alpha_i\phi_i$ is nonincreasing. Equality at $z_t$
therefore gives $Q_C(t)=C'(z_t)$. The same argument for $C_0$,
whose tangent intercept at $r$ is $t_0(r)$, gives
$Q_{C_0}(t)=\ee^{-t_0^{-1}(t)}$.

We can now subtract the limiting integral \emph{at each height}.
Expand $P(s)=g+\int_0^s P(t)^2\dd t$ and use Tonelli's theorem.
For $U$ the tail at height $t$ is $Q_C(t)$, and for $J(g)$ it
is $\int_{t_0^{-1}(t)}^\infty\ee^{-r}\dd r=Q_{C_0}(t)$. Hence
\begin{equation}\label{dual}
 \begin{aligned}
 U&=g+\int_0^1 P(t)^2 Q_C(t)\dd t,\\
 1=J(g)&=g+\int_0^1 P(t)^2 Q_{C_0}(t)\dd t.
 \end{aligned}
\end{equation}
In particular,
\[
 \frac{U-1}{q}=\int_0^1 P(t)^2 Z(t)\dd t,\qquad
 Z(t)=\frac{Q_C(t)-Q_{C_0}(t)}q .
\]
The maximizing points for the two slopes may differ. Fix
$t=t_0(r)$. On the limiting curve $C_0$, evaluating the slope
at a trial point $z$ in place of its maximizer $r$ incurs a loss
\[
 D(r,z)=\ee^{-r}-\frac{C_0(z)-t_0(r)}{z}
 =\frac{\ee^{-z}+(z-1-r)\ee^{-r}}z\ge0 .
\]
Comparing the two curves at this same $z$ gives
\[
 \frac1q\left(\frac{C(z)-t}{z}-Q_{C_0}(t)\right)
 =\frac{C(z)-C_0(z)}{qz}-\frac{D(r,z)}q,\qquad t=t_0(r).
\]
The first term may be positive. By \eqref{border} we can replace
$C$ there by $E_\alpha$ for an upper bound. The factor $q$ in
the denominator cancels because each factor $(1-\alpha_i z)_+$
agrees with $\ee^{-\alpha_i z}$ to first order in $\alpha_i z$.
More precisely, for $u=\min(d_*z,1)$ we have
\begin{equation}\label{smprod}
 \frac{E_\alpha(z)-C_0(z)}{qz}
 \le R_0(z):=z\ee^{-z}\left(\tfrac12+\tfrac u3+\tfrac{u^2}6\right).
\end{equation}
For $0\le w\le1$, multiply the cubic Taylor lower bound on
$\ee^w$ by $1-w\ge0$ to obtain
\[
 1-(1-w)_+\ee^w
 \le 1-(1-w)(1+w+w^2/2+w^3/6)
 =w^2(1/2+w/3+w^2/6).
\]
Now put $w_i=\alpha_i z$ and
$y_i=(1-w_i)_+\ee^{w_i}\in[0,1]$. If $w_i\le1$, then $w_i\le u$
and we may replace $w_i$ by $u$ inside the parentheses. If
$w_i>1$, then $u=1$ and $1-y_i=1\le w_i^2$, giving the same
bound. Since $\sum_i w_i^2=qz^2$, we obtain \eqref{smprod} from
\[
 E_\alpha(z)-C_0(z)
 =\ee^{-z}\left(1-\prod_i y_i\right)
 \le\ee^{-z}\sum_i(1-y_i)
 \le\ee^{-z}qz^2\left(\tfrac12+\tfrac u3+\tfrac{u^2}6\right).
\]

\subsection{How an early increase in \texorpdfstring{$T$}{T} restricts the slopes}
Suppose $T$ has already reached a height $t$ at time $z$
when the limiting curve $t_0$ has yet to reach it. The
two tangents with intercept $t$ must then touch their
respective graphs on opposite sides of $z$,
\[
 t_0(z)<t\le T(z)\quad\Longrightarrow\quad
 w=z_t\le z<r=t_0^{-1}(t).
\]
Thus the loss $D(r,w)$ is strictly positive \emph{for every
height in this interval}. Moreover, in estimating $Z$ we
can deduct at least a hundred times this loss, since we
have divided by $q$.

More precisely, \eqref{border}, \eqref{smprod} and $1/q\ge100$
give, at any trial point $w>0$ and height $0<t=t_0(r)<1$,
\begin{equation}\label{point}
 \frac1q\left(\frac{C(w)-t}{w}-Q_{C_0}(t)\right)
 \le R_0(w)-\frac{D(r,w)}q \le R_0(w)-100D(r,w).
\end{equation}
Maximizing over $w$ bounds $Z(t)$. If $T$ has reached $t$ by
time $z$, it suffices to consider $w\le z$. Indeed the tangent
to $C$ at $z$ gives, for $w\ge z$,
\[
 \frac{C(w)-t}{w}\le C'(z)+\frac{T(z)-t}{w}
 \le C'(z)+\frac{T(z)-t}{z}=\frac{C(z)-t}{z}.
\]

We use this observation in both directions. A proposed value
of $T(z)$ rules out late points of tangency at all lower heights.
Conversely, if $U$ is close to the upper bound found by allowing
all points of tangency, $T(z)$ cannot be so large as to rule
out too many good choices. This is how we shall control $W$.

To carry out the comparison once for all $z$, make a table
whose rows describe the limiting time $r$ and whose columns
describe the possible times of tangency $w$ for $C$. Partition
each axis into intervals ending with an unbounded one. In cell
$(h,j)$ use an upper bound $A^{\rm cell}_{hj}$ on
$R_0(w)-100D(r,w)$, valid also at finite endpoints in the
domain. We need the best value in a whole row and the best
value if only the first $j$ columns are available,
\[
 A_h=\max_j A^{\rm cell}_{hj},\qquad A_{hj}=\max_{k\le j}A^{\rm cell}_{hk},
 \qquad A(t)=A_h\quad\text{when }t_0^{-1}(t)\text{ lies in row }h.
\]
If $T$ reaches $t$ in or before column $j$, we may replace
$A_h$ by $A_{hj}$ in the bound $Z(t)\le A_h$ (at a row
boundary either bound applies). To account for all such
improvements together, denote the total slack by
\[
 \epsilon=\int_0^1P(t)^2[A(t)-Z(t)]\dd t\ge0 .
\]
Then \eqref{dual} gives
\begin{equation}\label{identityloss}
 (U-1)/q=\int_0^1P(t)^2 A(t)\dd t-\epsilon.
\end{equation}

\begin{lemma}\label{loss}
Let $r'$ be the right endpoint of a finite row. For any $z$ in column $j$, if $T(z)\ge t_0(r')$, then
\begin{equation}\label{prefixloss}
 \epsilon\ \ge\
 \sum_{h:\,r_{h+1}\le r'} (A_h-A_{hj})
 \left[P(t_0(r_{h+1}))-P(t_0(r_h))\right],
\end{equation}
where $r_h,r_{h+1}$ are the endpoints of row $h$.
\end{lemma}
\begin{proof}
For every height $0<t\le t_0(r')$ the hypothesis implies
$z_t\le z$. Thus in each of the indicated rows
$A(t)-Z(t)\ge A_h-A_{hj}$. Integrating against $P'=P^2$
gives the sum in \eqref{prefixloss}, and the omitted rows
contribute nonnegative slack.
\end{proof}

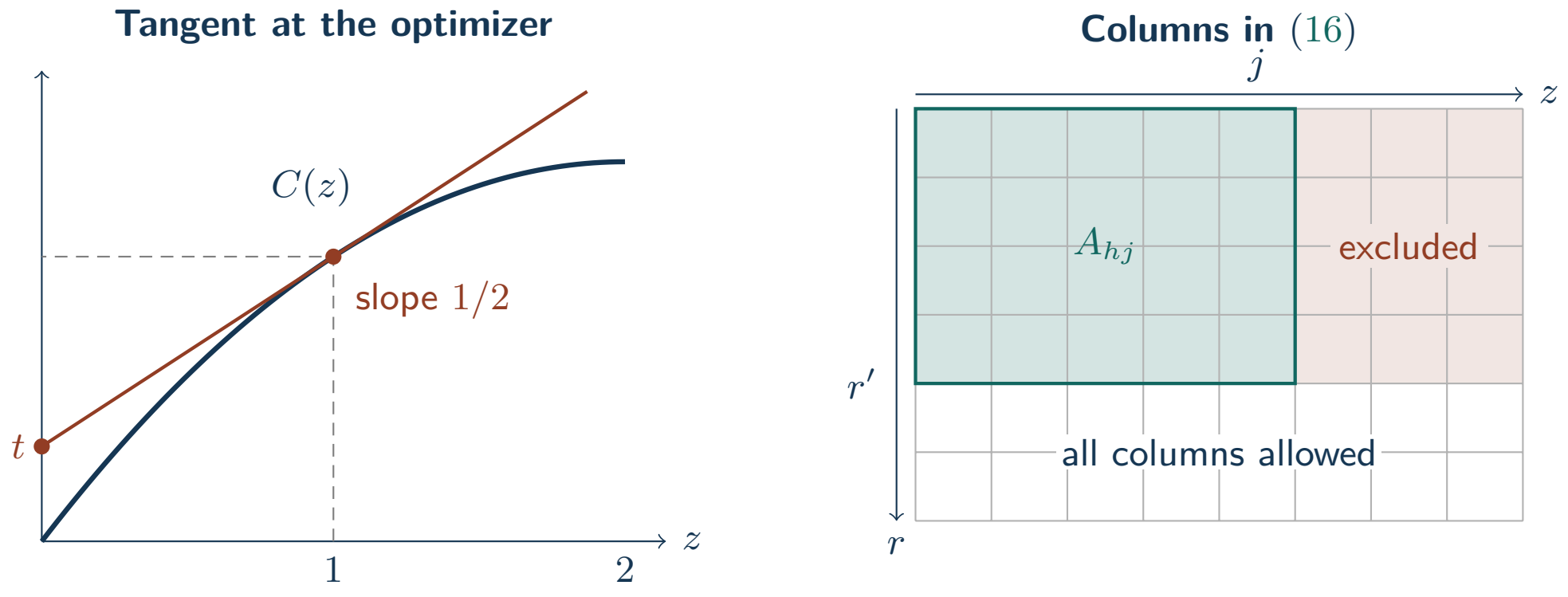
\begin{figure}[htbp]
\begin{center}
\begin{tikzpicture}[font=\footnotesize\sffamily]
\begin{scope}[x=2.42cm,y=3.15cm]
 \draw[->,navy] (0,0)--(2.14,0) node[right] {\(z\)};
 \draw[->,navy] (0,0)--(0,1.24);
 \draw[densely dashed,gray] (1,0)--(1,.75)--(0,.75);
 \draw[navy,very thick,domain=0:2,samples=75] plot (\x,{\x-\x*\x/4});
 \draw[rust,thick] (0,.25)--(1.87,1.185);
 \fill[rust] (1,.75) circle [radius=1.9pt];
 \fill[rust] (0,.25) circle [radius=1.9pt];
 \node[left,rust] at (0,.25) {\(t\)};
 \node[above left,navy] at (1.12,.84) {\(C(z)\)};
 \node[below,navy] at (1,0) {\(1\)};
 \node[below,navy] at (2,0) {\(2\)};
 \node[below right,rust] at (1.02,.73) {slope \(1/2\)};
 \node[above,navy,font=\footnotesize\sffamily\bfseries] at (1,1.27) {Tangent at the optimizer};
\end{scope}
\begin{scope}[xshift=7.25cm,yshift=3.59cm,x=.63cm,y=-.57cm]
 \node[navy,font=\footnotesize\sffamily\bfseries] at (4,-1.12) {Columns in \eqref{prefixloss}};
 \fill[sea!18] (0,0) rectangle (5,4);
 \fill[rust!13] (5,0) rectangle (8,4);
 \draw[gray!60,thin,xstep=.63cm,ystep=.57cm] (0,0) grid (8,6);
 \draw[sea,thick] (0,0) rectangle (5,4);
 \draw[navy,->] (0,-.21)--(8,-.21) node[right] {\(z\)};
 \draw[navy,->] (-.25,0)--(-.25,6) node[below] {\(r\)};
 \node[navy,left] at (-.29,4) {\(r'\)};
 \node[sea] at (2.5,2) {\(A_{hj}\)};
 \node[rust,fill=rust!13,inner sep=2pt] at (6.5,2) {excluded};
 \node[navy,fill=white,inner sep=1pt] at (4,5) {all columns allowed};
 \node[above,navy] at (4.5,-.16) {\(j\)};
\end{scope}
\end{tikzpicture}
\end{center}
\caption{The left panel illustrates the tangent for two IID
offers with equal speeds. At $z=1$, the tangent to $C(z)=z-z^2/4$
has intercept $t=1/4$ and slope $Q_C(t)=1/2$. This example has
$q=1/2$, outside the range of Proposition~\ref{smallclockprop}.
The right panel shows the restriction in Lemma~\ref{loss}.
If $T(z)\ge t_0(r')$ in column $j$, each row ending at or before
$r'$ needs only columns through $j$. We can replace $A_h$ by
$A_{hj}$ for each such row.}
\end{figure}

Suppose now that $\epsilon$ is known only to lie in a bin
$[e_-,e_+]$. In each column $j$ go down the rows until the sum
in \eqref{prefixloss} first exceeds $e_+$. If this happens at
$r'$, we know that $T(z)<t_0(r')$ throughout the column. Use
this bound whenever it improves $T(z)\le\min(1,z)$. We can
now maximize $(T(z)-u)/z$ over the columns and integrate the
resulting upper bound on $W(u)$ to estimate both $B_0(0)$
and $B_0(d_*)$.

Thus the right endpoint of the bin limits the correction in
\eqref{smallgoal}, while the left endpoint is an amount we may
deduct from the unrestricted estimate of $(U-1)/q$. We add
the two estimates \emph{within} a bin before maximizing over
bins.

\begin{proof}[Conclusion of Proposition~\ref{smallclockprop}]
The finite calculation in Appendix~\ref{smcheck} bounds the right
side of \eqref{smallgoal} by $-0.00056<-10^{-4}$ over all bins
and in the remaining case $\epsilon\ge4/5$. Multiplying by $q>0$
proves \eqref{casesmall}. Thus even when all speeds are small
the weighted average stays strictly below one, with a margin
proportional to $q$.
\end{proof}

There is some latitude in $\kappa$. In \eqref{smallgoal} the
benefit in the numerator is linear in $\kappa$, the cost at
least quadratic. With the same table, the upper bounds at
$\kappa=1.43,1.45,1.47$ are respectively about $0.000175$,
$-0.000561$, and $-0.00124$ (replace $1.45$ in the last
integration of Appendix~\ref{smcheck}). Thus even this small
change can affect the sign of the estimate. Only $1.45$ is
used in the proof.

\section{Reduction to a nonincreasing function}\label{biganalytic}
\begin{prop}[A distinguished largest speed]\label{bigclockprop}
If $q\ge 0.01$ and $d\le 0.802$, index any fastest label by $1$. There exists $B\in[2d,12]$ such that
\begin{equation}\label{casebig}
 (1+B)\alpha_1(L_1-1)+\sum_{i\ne1}(1+2\alpha_i)\alpha_i(L_i-1)
 <-4\cdot10^{-6}.
\end{equation}
\end{prop}

The reason for imposing $B\ge2d$ is that we may then give the
largest multiplier to label $1$ without reversing the order of
any two distinct speeds. The upper bounds on the multipliers
serve a different purpose. When we divide by their weighted
mean in \eqref{reweight}, we must still have a margin of order
at least $1/n$.

In Proposition~\ref{bigclockprop} we have $q\ge0.01$ and
$d\le 0.802$. Index a fastest label by $1$ and put
\[
 \alpha_1=d,\qquad v=\sum_{i\ne1}\alpha_i^2=q-d^2 .
\]
There is now a label of speed at least $0.01$, since
$d\ge q$. We can give it considerable extra weight. To
benefit from doing so, however, we must keep track of the
fact that this particular label cannot preempt itself.
The estimate for dispersed speeds allowed each label to
incur its cost at the worst possible time for that label.
Here we use the common distribution $T$ more directly.

Recall that $S_i=\exp(-H_i)$, where $H_i$ is the cumulative
hazard of a qualifying arrival of $i$ if the measures are
feasible. The sum $\sum_i H_i=-\log(1-gT)$ is known as
soon as we know $T$. For each individual $H_i$ the normalization
\eqref{norm} gives one integral. Using it to estimate the extra
weight leaves a common integrand against $\sum_i\dd H_i$.
Thus $T$ is the only unknown function supplied by the laws.
We are free to choose the tangents used to bound the integrals.

\paragraph{Working at a slightly larger target.}
We prove \eqref{casebig}, with its fixed margin below zero, at
the upper bound $a=0.74544034$ on $\ga$ from Appendix~\ref{root}.
To see why this suffices, consider the factor $P_g(T)S_i$ in
\eqref{loads}. For $0<g<1$, writing $P_g(T)=g\exp(\sum_j H_j)$
and canceling the term $H_i$ in the exponent gives
\[
 P_g(T(r))S_i(r)
 =g\exp\left(\int_0^r P_g(T(u))\dd(T-T_i)(u)\right).
\]
Since $\dd(T-T_i)$ is nonnegative, the right side increases with $g$.
Integrating against $-\dd\phi_i$ shows that each $L_i$ increases with $g$.
For the rest of the proof of Proposition~\ref{bigclockprop}, set
$g=a$. Write $H(t)$ for the sum of the $H_i$ at height $t$, so
\[
 H(t)=-\log(1-at),\qquad P(t)=P_a(t)=H'(t)=\frac a{1-at}.
\]

\subsection{Reciprocal coordinates}
A contribution at time $r$ enters an integral up to $1/x$
precisely for $0<x\le1/r$. Thus in both $\int\dd T_i/r=\alpha_i$
and $\alpha_i L_i=\int S_i\,\dd H_i/r$, the factor $1/r$ can be
read as a length. Since $T$ is the law of the time when the second
largest value clears the winner's threshold, the tail of its
reciprocal is the nonincreasing function we call the \emph{profile},
\[
              \T(x)=T(1/x)\quad(x>0),\qquad \T(0)=1 .
\]

The area under the profile is the mean of $1/r$, already
computed in \eqref{norm} on summing over the labels. Better
still, the area up to any $x>0$ is determined by the chance
that the \emph{winner} qualifies at $1/x$. We have
\begin{equation}\label{prefix}
 \int_0^x\T(w)\dd w=xC(1/x)\le
 x\left[1-\prod_i(1-\alpha_i/x)_+\right],\qquad
 \int_0^\infty \T(w)\dd w=1 .
\end{equation}
Indeed, differentiating $xC(1/x)$ gives $C(1/x)-C'(1/x)/x=\T(x)$
by \eqref{T}. The inequality follows from \eqref{border} with
$b_i=\alpha_i/x$. Both sides tend to zero at the origin since
they lie between zero and $x$.

For the total mass, integrate
$\T(x)=\sum_i\int_0^{1/x}\dd T_i(r)$ over $x>0$ and interchange
the integrals. A fixed $r>0$ occurs for
$0<x\le1/r$, so the result is $\sum_i\int\dd T_i(r)/r=1$.
Applying the same argument to
$1-S_i(1/x)=\int_0^{1/x}\alpha_i r\dd G_i(r)$ gives the first
of the following identities. The second follows from
$(1-aT)\dd H_i=a\dd T_i$ and \eqref{norm}.
\begin{align}
 \alpha_i L_i&=\int_0^\infty [1-S_i(1/x)]\dd x,
 &a\alpha_i&=\int_0^\infty \frac{1-aT(r)}r\dd H_i(r).\label{hboth}
\end{align}
The measures have no atom at zero. Also
$\int\dd H_i(r)/r\le P(1)\alpha_i$, which ensures integrability
when we use the moment in \eqref{hboth}.

\subsection{Eliminating the individual measures}
At fixed $x$, the integrand in \eqref{hboth} is $1-\ee^{-h}$
with $h=H_i(1/x)$. The bound $1-\ee^{-h}\le h$ sums to
$H(\T(x))$ for unit weights. With unequal weights the sum of
the linear terms still depends on the individual $H_i$. Fix
$B\in[2d,12]$ and write the weights as $1+\beta_i$, where
\[
 \beta_1=B,\qquad \beta_i=2\alpha_i\ (i\ne1),\qquad
 \theta_i=\frac{\beta_i}{1+\beta_i}.
\]
In particular, $0\le\beta_i\le B$ for all $i$.

At $h=-\log(1-u)$, $0\le u<1$, the tangent bound reads
\[
 1-\ee^{-h}\le (1-u)h+\Psi(u),\qquad
 \Psi(u)=u+(1-u)\log(1-u) \qquad(h\ge0).
\]
The choice $u=\theta_i$ would cancel the extra multiplier
in the linear term, since $(1+\beta_i)(1-u)=1$. Unfortunately,
it would leave a constant positive intercept to integrate
over the whole half-line. Far out, where $H_i(1/x)$ is small,
we can instead take the tangent at zero. This eliminates the
intercept at the expense of the full slope $1+\beta_i$.

Allow a gradual transition by taking $u=\theta_i y(x)$, where
$y$ is any nonincreasing function from $[0,\infty)$ to $[0,1]$
with compact support. The intercept is now integrable. Writing
$s=1/r$ and $Y(s)=\int_0^s y(x)\dd x$, we obtain for the linear term
\[
 \int_0^\infty [1+\beta_i(1-y(x))]H_i(1/x)\dd x
 =\int_0^\infty \{s+\beta_i[s-Y(s)]\}\dd H_i(r).
\]
The first term sums as desired. We could replace $\beta_i$
in the second by $B$, but then even an arbitrarily slow label
would have the multiplier of the fastest one. The second
identity of \eqref{hboth} lets us keep the true multiplier on
part of this term. In the new variables that identity reads
\[
          \int s(1-at)\dd H_i(r)=a\alpha_i,\qquad
          s=1/r,\quad t=T(r).
\]
We subtract a multiple of $s(1-at)$ and use the bound
$\beta_i\le B$ only where the remainder is positive.
For $0<c\le1$,
\begin{align*}
 \beta_i[s-Y(s)]
 &=c\beta_i s(1-at)+\beta_i[s(1-c+cat)-Y(s)]\\
 &\le c\beta_i s(1-at)+B[s(1-c+cat)-Y(s)]_+ .
\end{align*}
The last term is independent of $i$, and the moment terms sum
to $ca(Bd+2v)$. Subtracting the extra weight $Bd+2v$ in
\eqref{casebig} leaves a known negative term. With
$K(x)=\sum_i(1+\beta_i)\Psi(\theta_i y(x))$ the sum of the
intercepts, $\sum_i\dd H_i=P(T)\dd T$ gives
\begin{align}
 \sum_i(1+\beta_i)\alpha_i(L_i-1)
 &\le -1-(1-ca)(Bd+2v)+\int_0^\infty K(x)\dd x\nonumber\\
 &\quad +\int_0^\infty P(t)\{s+B[s(1-c+cat)-Y(s)]_+\}\dd T(r) .
 \label{dualbig}
\end{align}
Increasing $B$ enlarges the deduction $(1-ca)Bd$ but also the
first intercept and the coefficient of the common remainder.
A larger $Y(s)$ can make that remainder vanish. Both integrals
are finite since $K$ is bounded with compact support and the
last integrand is at most $(1+B)P(1)/r$.

\subsection{Expressing the bound as a local integral}\label{local}
To evaluate \eqref{dualbig} directly from the profile we must
eliminate the times at which $T$ reaches each height. For fixed
height $t'$ the first term $s=1/r$ in braces is the length
of $(0,s]$. The positive part contributes only on a terminal
portion of this interval. To locate it, vary the endpoint $x$
and compare the average of $1-y$ up to $x$ with $c(1-at')$.
Writing $\rho(x)=1-Y(x)/x$ and $\rho(0)=1-y(0)$, we have
\[
 \mathcal A(x,t')=[x(1-c+cat')-Y(x)]_+
       =x[\rho(x)-c(1-at')]_+\quad (x>0),\qquad \mathcal A(0,t')=0.
\]
Since $y$ is nonincreasing, $\rho$ is nondecreasing and
$\rho(x)\le1-y(x)$. Once the average exceeds $c(1-at')$,
the derivative of $\mathcal A$ almost everywhere depends on the
current value of $y$. Both cases are described by
\[
 m(x,t')=[1-y(x)-c(1-at')]\one_{\{\rho(x)>c(1-at')\}}.
\]
We claim that $\mathcal A(s,t')=\int_0^s m(x,t')\dd x$.
If $s(1-c+cat')-Y(s)\le0$, the indicator vanishes on $(0,s]$
by monotonicity of $\rho$. Otherwise let $b$ be the last zero
of $x(1-c+cat')-Y(x)$ in $[0,s]$. Such a zero exists by
continuity and $Y(0)=0$. The indicator vanishes on $(0,b]$
and equals one on $(b,s]$. Integration over this last interval
gives the claim since $Y(b)=b(1-c+cat')$.

Where the indicator is one, $1-y(x)\ge\rho(x)>c(1-at')$, so
$m\ge0$. By Tonelli's theorem the last integral in
\eqref{dualbig} equals
\begin{align*}
 &\int_0^\infty\int_0^{1/r} P(T(r))[1+B m(x,T(r))]\dd x\dd T(r)\\
 &\qquad=\int_0^\infty\int_0^{\T(x)} P(t')[1+B m(x,t')]\dd t'\dd x
 =\int_0^\infty f(x,\T(x))\dd x .
\end{align*}
Indeed, for each $x>0$ the times satisfy $r\le1/x$, and the
continuous cumulative mass $T(r)$ sends $\dd T$ on this interval
to length measure on $[0,\T(x)]$. Thus
\begin{equation}\label{monoslope}
 f(x,t)=\int_0^t P(t')\left[1+B(1-y(x)-c(1-at'))
             \one_{\{\rho(x)>c(1-at')\}}\right]\dd t' .
\end{equation}

Increasing either $x$ or $t'$ can only increase the indicator
and its coefficient in $m$.
Since $P$ is positive, increasing and bounded, the integrand in
\eqref{monoslope} is bounded, nonnegative and nondecreasing in
each variable. Integrating in $t'$ gives two properties we use
in Section~\ref{partitiondp}.
\begin{enumerate}
\item We have $f(x,0)=0$. As a function of $t$, $f(x,t)$ is convex
and Lipschitz with a constant independent of $x$.
\item The function $f$ has \emph{increasing differences}. For
$t_1\le t_2$, the increment $f(x,t_2)-f(x,t_1)$ is nondecreasing in $x$.
\end{enumerate}
Increasing differences will allow us to average $f$ in $x$ over
each grid cell, and convexity will allow us to transfer mass
between adjacent intervals.

For the tail we use a bound uniform in $x$. Replacing $1-y$ by
one leaves the nonnegative factor $1-c(1-at')$, since $c\le1$.
We can then replace the indicator by one. Since $P(t')(1-at')=a$,
we obtain
\begin{equation}\label{tailf}
 0\le f(x,t)\le (1+B)H(t)-Bcat .
\end{equation}

For a constant piece of the profile, we can evaluate the integral
of $f$ from the two endpoints. Define
\[
 R(x,t)=\int_0^t P(t')\mathcal A(x,t')\dd t'
       = x\int_0^{H(t)}[\rho(x)-c\ee^{-u}]_+\dd u,\qquad R(0,t)=0.
\]
The second form uses $u=H(t')$. With $t$ fixed, integrate
\eqref{monoslope} from $0$ to $x$ in the first variable.
Interchanging integrals and using $\int_0^x m(w,t')\dd w=\mathcal A(x,t')$
gives
\begin{equation}\label{integratedprofile}
 \int_0^x f(u,t)\dd u=xH(t)+BR(x,t)\qquad(x\ge0).
\end{equation}

\subsection{Uniform estimates on a parameter rectangle}
Two terms in \eqref{dualbig} still depend on the speeds even
after we specify the profile. One is the deduction proportional
to $Bd+2v$. The other is the cost $K$ of the tangents.
Both can be large for the same reason, namely that the
slower labels have a large sum of squared speeds $v$. We
combine the terms in $v$ before bounding $v$ on the rectangle.

Since $q\le d\sum_i\alpha_i=d$ and $q\ge0.01$,
we have $d\ge0.01$ and $0.01-d^2\le v=q-d^2\le d(1-d)\le1/4$.
Also $v\le(\sum_{i\ne1}\alpha_i)^2=(1-d)^2$. Thus the pairs
we have to consider lie in the region
\[
 0.01\le d\le0.802,\qquad
 \max(0,0.01-d^2)\le v\le\min\{1/4,d-d^2,(1-d)^2\}.
\]
We cover this region by closed rectangles. For a given rectangle
\[
0<d_0\le d\le d_1\le 0.802,\qquad 0\le v_0\le v\le v_1,
\]
we are free to choose $B\in[2d_1,12]$, $c$ and $y$ afresh.
This fixes the contribution of label $1$ to $K$, with
$\theta=B/(1+B)$. For the remaining labels, the quadratic
term of $\Psi$ gives a sum we can estimate in terms of $v$.
For $0\le u<1$,
\[
 \Psi(u)=\sum_{j\ge2}\frac{u^j}{j(j-1)}
 \le \frac{u^2}2+\frac{u^3}{6(1-u)} .
\]
For $i\ne1$, substituting $u=\theta_i y$ and using $1-\theta_i y\ge1/(1+2\alpha_i)$ gives
\[
 (1+2\alpha_i)\Psi(\theta_i y)
 \le 2\alpha_i^2 y^2\frac{1+2\alpha_i y/3}{1+2\alpha_i}.
\]
The crude bound $2vy^2$ obtained by dropping the fraction
would be convenient if we could afford its integral. What
we can afford in \eqref{dualbig} is $2v(1-ca)$. We therefore
keep the difference between the fraction and one, writing
the fraction as $1-2(1-y/3)\alpha_i/(1+2\alpha_i)$. This gives
\[
 \sum_{i\ne1}(1+2\alpha_i)\Psi(\theta_i y)
 \le 2v y^2-4y^2(1-y/3)\sum_{i\ne1}\frac{\alpha_i^3}{1+2\alpha_i}.
\]
The last sum is subtracted, so we need a lower bound on it.
We use Cauchy--Schwarz in the following form. For
$z=v/(1-d+2v)$, expand $\alpha_i[\alpha_i-z(1+2\alpha_i)]^2\ge0$,
divide by $1+2\alpha_i$ and sum over $i\ne1$ to obtain
\[
 \sum_{i\ne1}\frac{\alpha_i^3}{1+2\alpha_i}
 \ge 2zv-z^2(1-d+2v)
 =\frac{v^2}{1-d+2v}.
\]
This lets us factor out $2vy^2$.
In the remaining factor we subtract a nonnegative multiple of
$v/(1-d+2v)$. This ratio is nondecreasing in both $v$ and $d$,
so using its value at $(d_0,v_0)$ gives
\[
 K(x)\le (1+B)\Psi(\theta y(x))
 +2v\,y(x)^2\frac{1-d_0+2v_0 y(x)/3}{1-d_0+2v_0}.
\]
We can now collect the terms in $v$. Put
\begin{align*}
 K_1&=\int_0^\infty (1+B)\Psi(\theta y(x))\dd x,\\
 \tau&=2\left[1-ca-\int_0^\infty
 y(x)^2\frac{1-d_0+2v_0 y(x)/3}{1-d_0+2v_0}\dd x\right].
\end{align*}
The combined term is $-\tau v$. The certificate for each rectangle
checks $\tau\ge0$, so $-\tau v\le-\tau v_0$. Likewise $ca<1$
gives $-Bd(1-ca)\le-Bd_0(1-ca)$. With \eqref{monoslope}, the
upper bound on the weighted excess in \eqref{dualbig} becomes
\begin{equation}\label{boxgoal}
  -1-Bd_0(1-ca)-\tau v_0+K_1+\int_0^\infty f(x,\T(x))\dd x .
\end{equation}

\subsection{A common prefix bound}
We still have to specify which profiles to allow in
\eqref{boxgoal}. By \eqref{prefix} their mass up to $x$ is
bounded by $x$ times the probability of at least one qualifying
offer. With just a bound $d_1$ on the speeds we could make this
probability as large as possible by concentrating the speeds.
But that might give a sum of squares far larger than the
rectangle allows.

For $x>d_1$ consider instead
\[
  -\log\prod_i(1-\alpha_i/x)
      =\frac1x+\sum_i F(\alpha_i^2),\qquad
  F(u)=-\log(1-\sqrt u/x)-\sqrt u/x.
\]
The linear term uses the total speed exactly. We can now
concentrate the \emph{squares} without having to preserve the
total speed a second time. Indeed, $F(0)=0$ and
$F'(u)=1/[2x(x-\sqrt u)]$ is positive and increasing on
$(0,d_1^2)$. By continuity $F$ is nonnegative and convex on
the closed interval.

We shall use the same elementary argument twice, first
to bound the available sum of squares and then to bound
the sum of $F$ at these squares. Suppose the coordinates lie
in $[0,b]$ and their sum is at most $kb+w$, where $k$ is a
nonnegative integer and $0\le w\le b$. For any nonnegative
convex function $h$ on $[0,b]$ with $h(0)=0$, the sum of
its values at the coordinates is at most $kh(b)+h(w)$.

To see this, induct on the number of coordinates. For the
empty sum use nonnegativity. If the first coordinate $u$
is at most $w$, the remaining sum is at most $kb+(w-u)$.
Apply induction and use $h(u)+h(w-u)\le h(0)+h(w)$.
If $u>w$, then $k\ge1$ and the remaining sum is at most
$(k-1)b+(b+w-u)$. This time use
$h(u)+h(b+w-u)\le h(w)+h(b)$. Both inequalities follow
from convexity, since the two arguments on the left lie
between those on the right and have the same sum.

First apply this to the speeds, with the function $u^2$ and
$b=d_1$. Together with the rectangle bound we obtain
\[
 j=\lfloor1/d_1\rfloor,\qquad
 q\le q_+:=\min\{jd_1^2+(1-jd_1)^2,\ d_1^2+v_1\}.
\]
Next distribute $q_+$ among squared speeds capped at $d_1^2$.
The resulting speeds and unused linear mass are given by
\[
 k=\lfloor q_+/d_1^2\rfloor,\qquad
 \omega=\sqrt{q_+-kd_1^2},\qquad \ell=1-kd_1-\omega .
\]
Here $1\le k\le j$. If $k<j$, then $kd_1+\omega\le jd_1\le1$.
If $k=j$, the upper bound on $q_+$ gives $\omega\le1-jd_1$.
Thus $\ell\ge0$. In fact, for the following argument it suffices
to choose $k\ge1$ and $0\le\omega\le d_1$ with
\[
 kd_1^2+\omega^2\ge q_+,\qquad \ell=1-kd_1-\omega\ge0 .
\]
This allows us to round the square root up in Appendix~\ref{polygon}.

The original sum of speeds has already contributed $1/x$.
For the remainder $F$ we need only the upper bound
$\sum_i\alpha_i^2\le kd_1^2+\omega^2$. Applying the argument
above with $h=F$, $b=d_1^2$ and $w=\omega^2$~gives
\[
\begin{aligned}
 -\log\prod_i(1-\alpha_i/x)
 &\le 1/x+kF(d_1^2)+F(\omega^2)\\
 &=-k\log(1-d_1/x)-\log(1-\omega/x)+\ell/x .
\end{aligned}
\]
The last term is the part of the original $1/x$ left over
after accounting for the concentrated speeds. Thus the product
is at least $(1-d_1/x)^k(1-\omega/x)\ee^{-\ell/x}$. For
$x\le d_1$ we use only $\T\le1$. By \eqref{prefix}, a common
upper bound for $\int_0^x\T$ throughout the rectangle is
\begin{equation}\label{common}
 C_+(x)=
 \begin{cases}
 x,&0\le x\le d_1,\\
 x[1-(1-d_1/x)^k(1-\omega/x)\exp(-\ell/x)],&x>d_1.
 \end{cases}
\end{equation}

A numerical grid will require upper bounds \emph{between}
sample points as well. We prove that we can use the tangents
to $C_+$, including across $d_1$. For $x>0$ put
\[
 \Theta(x)=(1-d_1/x)_+^k(1-\omega/x)_+\ee^{-\ell/x},
 \qquad C_+(x)=x[1-\Theta(x)].
\]
The lines $x$ and $1$ both bound $C_+$ from above. Indeed, the factors lie in
$[0,1]$, so $1-\Theta(x)$ is bounded by the sum of their deficits
from one, at most $(kd_1+\omega+\ell)/x=1/x$.

For $z>d_1$ it suffices to bound $\Theta$ from below by an
affine function of $1/x$, with equality at $z$, since then
our upper bound on $x(1-\Theta)$ will be affine in $x$.
Each factor separately admits such a bound $u+hv$, where
$u$ is its value at $z$ and $h=1/z-1/x$. For $(1-b/x)_+$
we have $v=b$, and for $\ee^{-\ell/x}$ we can take
$v=\ell\ee^{-\ell/z}$ by $\ee^{h\ell}\ge1+h\ell$.

We cannot simply multiply the bounds, which may be negative.
Observe, however, that the increments of the factors from
$z$ all have the same sign. Thus if two products $A,B$ have lower
bounds $u+hv,w+hy$ with $u=A(z),w=B(z)$, then
$(A-u)(B-w)\ge0$, whence
\[
 AB\ge uw+w(A-u)+u(B-w)\ge uw+h(wv+uy).
\]
By induction, $\Theta(x)\ge\Theta(z)+h z^2\Theta'(z)$, since
the coefficient of $h$ follows the product rule. Multiplying by
$-x$ and adding $x$ gives the desired upper line for $C_+$.
It also holds at zero by continuity.

At every point one of these upper lines touches $C_+$, so their
infimum equals $C_+$ and is concave. Nonnegativity then implies
that $C_+$ is nondecreasing, since a negative secant slope would
eventually force it below zero. It tends to one since the
coefficient of $1/x$ in $\Theta(x)$ is $-(kd_1+\omega+\ell)=-1$.

For a given rectangle, the constant in \eqref{boxgoal} and $f$
are now fixed. All dependence on the unknown laws has been
reduced to a single nonincreasing function $\T$. We can maximize
over all such profiles of mass one satisfying
$\int_0^x\T(u)\dd u\le C_+(x)$ for every $x\ge0$, including
profiles that no family of offers realizes.

\section{An upper bound by interval partitions}\label{partitiondp}
The unknown in \eqref{boxgoal} is now the way one unit of
mass is distributed along the half-line. The prefix constraint
limits how far left the mass can be placed. Taking equality
everywhere would concentrate it as far to the left as possible.
But a given increase in height is worth more farther to the
right, by increasing differences. Thus even though the integrand
is convex in height, we have to allow some averaging of the
slopes of the prefix bound.

We first enlarge the class of profiles by replacing $C_+$ with a
concave polygon $\C\ge C_+$. Chords of $C_+$ lie below its graph,
so Appendix~\ref{polygon} constructs $\C$ from tangents. Write
the grid as $0=x_0<x_1<\cdots<x_m=X$, with $m$ cells and $X\ge1$.
We require $\C$ to be globally concave and affine on each closed
cell $\overline I_j=[x_{j-1},x_j]$, with $I_j=(x_{j-1},x_j)$,
$\C(0)=0$, slopes $\C'$ in $[0,1]$, and
$\C(x)=1$ for $x\ge X$. Extra grid points on the flat part
are allowed. Consider any nonincreasing $\T:[0,\infty)\to[0,1]$ with
\begin{equation}\label{polymajor}
 \int_0^\infty \T(x)\dd x=1,\qquad
 \int_0^s \T(x)\dd x\le\C(s)\quad(s\ge0).
\end{equation}

If the prefix integral of $\T$ meets $\C$ at $s$ and $e$,
the mass between these points is prescribed. The simplest
way to distribute it is uniformly, making the prefix integral
follow the chord from $s$ to $e$. We call such an interval a
\emph{block}. We shall show that it suffices to consider
profiles made up of finitely many blocks, even though
\eqref{polymajor} allows infinitely many changes of height.

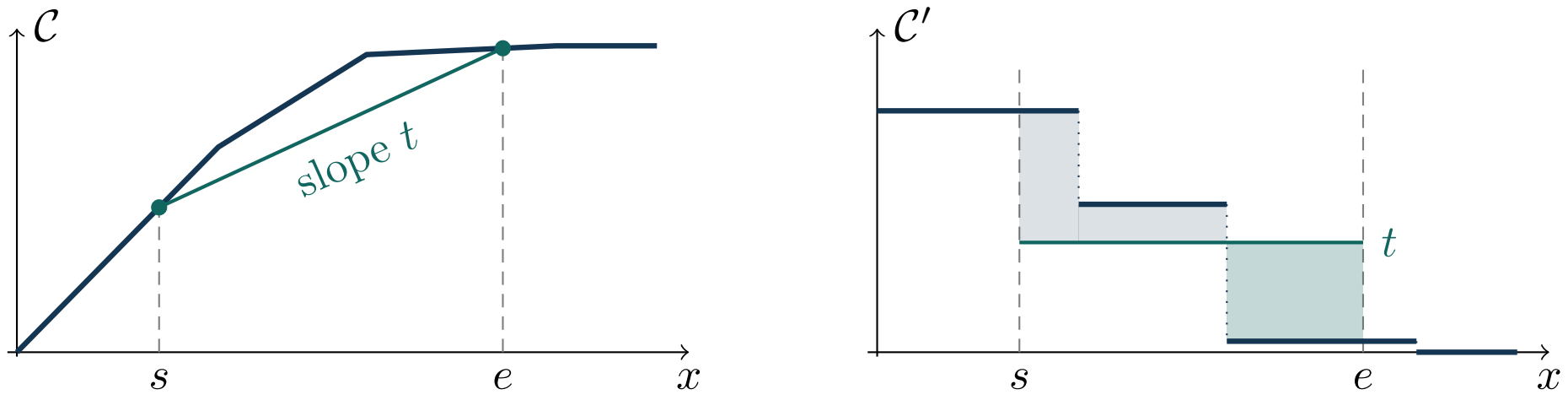
\begin{figure}[!hb]
\centering
\begin{tikzpicture}[x=0.93cm,y=0.86cm,font=\small]
 \draw[->,thin] (-.08,0)--(5.67,0) node[below] {$x$};
 \draw[->,thin] (0,-.04)--(0,2.95);
 \node[above right] at (0,2.68) {$\C$};
 \draw[densely dashed,gray] (1.20,0)--(1.20,1.32)
      (4.10,0)--(4.10,2.77);
 \draw[ink,very thick] (0,0)--(1.70,1.87)--(2.95,2.7125)--(4.55,2.7925)--(5.40,2.7925);
 \draw[accent,thick] (1.20,1.32)--(4.10,2.77);
 \fill[accent] (1.2,1.32) circle(1.8pt) (4.1,2.77) circle(1.8pt);
 \node[below] at (1.20,0) {$s$};
 \node[below] at (4.10,0) {$e$};
 \node[accent,below,rotate=24] at (2.75,2.05) {slope $t$};
 \begin{scope}[xshift=6.75cm]
 \draw[->,thin] (-.08,0)--(5.67,0) node[below] {$x$};
 \draw[->,thin] (0,-.04)--(0,2.95);
 \node[above right] at (0,2.68) {$\C'$};
 \draw[densely dashed,gray] (1.20,0)--(1.20,2.60)
      (4.10,0)--(4.10,2.60);
 \fill[ink,opacity=.15] (1.20,1.0) rectangle (1.70,2.20);
 \fill[ink,opacity=.15] (1.70,1.348) rectangle (2.95,1.0);
 \fill[accent,opacity=.25] (2.95,.10) rectangle (4.1,1.0);
 \draw[ink,very thick] (0,2.20)--(1.70,2.20)
  (1.70,1.348)--(2.95,1.348) (2.95,.10)--(4.55,.10) (4.55,0)--(5.40,0);
 \draw[ink,thin,dotted] (1.7,2.20)--(1.7,1.348) (2.95,1.348)--(2.95,.10)
 (4.55,.10)--(4.55,0);
 \draw[accent,thick] (1.20,1.0)--(4.10,1.0) node[right] {$t$};
 \node[below] at (1.20,0) {$s$};
 \node[below] at (4.10,0) {$e$};
 \end{scope}
\end{tikzpicture}
\caption{A block of a profile obtained by averaging slopes. The chord of $\C$ on $[s,e]$
has slope $t$, the average of $\C'$ on that interval. The vertical
scales differ between panels. On the right, the shaded area lost by
lowering the first two steps to $t$ equals the area gained by raising
the last step. Either endpoint can lie inside a grid cell.}
\label{fig:chord}
\end{figure}

We use $f$ from \eqref{monoslope}. For this section we may take
any $0<a<1$, $B\ge0$, $0<c\le1$ and nonincreasing $y$ with
values in $[0,1]$, even without compact support. As shown in
Section~\ref{local}, $f$ vanishes at $t=0$, is nonnegative,
convex and uniformly Lipschitz in $t$,
and has increasing differences. Thus $f(x,t_2)-f(x,t_1)$ is
nondecreasing in $x$ whenever $t_1\le t_2$. We also have
\[
 f(x,t)\le(1+B)H(t)-B c a t .
\]

\subsection{Why it suffices to consider blocks}\label{blocks}
To move a block endpoint inside a cell, we want its integral
at fixed height to change linearly with the distance moved.
We can arrange this by averaging $f$ over the cell. To see
the direction of the error, think of a drop from $u$ to $t$
inside the cell. The extra reward from height $u$ instead
of $t$ is earned on the left of the drop, precisely where
$f(x,u)-f(x,t)$ is smallest. Replacing this difference by
its cell average can only help.

For $w_j=x_j-x_{j-1}$ set
\[
 f_j(t)=\frac1{w_j}\int_{I_j} f(x,t)\dd x .
\]
Let $\bar f$ equal $f_j$ on cell $I_j$ and $f$ beyond $X$.
It remains convex in height and has the same Lipschitz bound
$L=(1+B)P(1)$. We call the integral over an interval its
\emph{score}, specifying whether we use $f$ or $\bar f$ when
necessary. To compare the two scores for a nonincreasing step
profile, consider first a fixed height $t$ and put
\[
 E(x,t)=\int_0^x[\bar f(w,t)-f(w,t)]\dd w.
\]
At grid points and beyond $X$ this error vanishes. Elsewhere
we only need to know how it changes with the height. In fact,
a drop from $u$ to $t$ at $x$ contributes $E(x,u)-E(x,t)$ to
the change in score when we sum over the constant pieces.

Each such contribution is nonnegative. By increasing
differences, the primitive of $f(w,u)-f(w,t)$ is convex,
and averaging over a cell replaces that primitive by its
chord. This proves the desired inequality on any $[0,L_*]$
with $L_*\ge X$ for a nonincreasing step profile.

\paragraph{Reduction to averages of slopes.}
More precisely, partition $[0,X_*)$, for some finite $X_*\ge X$,
into finitely many blocks. On $[s,e)$ take the height
\[
 t(s,e)=\frac{\C(e)-\C(s)}{e-s}
       =\frac1{e-s}\int_s^e \C'(x)\dd x
\]
and set $\T$ to zero for $x\ge X_*$. Then the prefix integral
agrees with $\C$ at the block endpoints and follows its chord
between them (Figure~\ref{fig:chord}). Concavity of $\C$ puts
these chords below $\C$ and makes their slopes nonincreasing.

Suppose we can find a function $\widetilde D$, vanishing at
zero and constant after $X$, such that the score of each block
satisfies
\[
 \int_s^e\bar f(x,t(s,e))\dd x\le \widetilde D(e)-\widetilde D(s)
 \qquad(0\le s<e).
\]
For a partition into blocks these differences sum to
$\widetilde D(X)$. We claim that this same bound holds for
the original integral of $f$ for every $\T$ satisfying
\eqref{polymajor}. This reduction is related to the description
of extreme points under majorization in \cite{kms}.

\emph{Approximation on a finite mesh.} Fix $L_*\ge X$ and divide
$[0,L_*]$ into intervals of width $\delta=L_*/n$. On each interval
$[s,e)$ replace $\T$ by its mean. These heights are nonincreasing,
and the prefix integrals at mesh points are unchanged. Between
mesh points the new prefix is affine and lies below $\C$ by
concavity. Only this mesh is refined. The polygon stays fixed,
and its nodes need not be mesh points.

The loss in the integral of $f$ on $[s,e)$ is at most
$L\delta[\T(s)-\T(e)]$, since the mean lies
between these two heights. These errors sum to at most $L\delta$.
Passing to $\bar f$ can now only increase the score through $L_*$.

The step profile may still be missing mass
$\sigma=\int_{L_*}^\infty\T(x)\dd x$. If $\sigma>0$, monotonicity
gives $\T(L_*)>0$, so we can append one step of height $\T(L_*)$
and length $\sigma/\T(L_*)$. Beyond $L_*$ the polygon is constant
at one. Hence we preserve \eqref{polymajor}, and the additional
score is nonnegative. If $\sigma=0$ no extension is needed.

It remains to bound the score of the resulting step profile
for $\bar f$. Denote its right endpoint by $X_*\ge L_*$.

\emph{Transferring mass.} Draw the prefix integral of the step
profile under $\C$. At a point of contact we can cut the
problem in two, since the mass on each side is fixed. If the
next corner lies strictly below $\C$, lowering it transfers
mass from the first step to the second until they merge.
Raising it transfers mass the other way until we reach $\C$
or the second step merges with its successor. By convexity it
suffices to bound the score at both extremes.

Starting at any point of contact $s$, we show that the remaining
score is at most $\widetilde D(X_*)-\widetilde D(s)$ by induction
on the number of steps left. Both $0$ and $X_*$ are contact
points, also called tight points. At $X_*$ the remaining score
is zero. If the first step ends at a tight point $e$, its
height is $t(s,e)$. Add the assumed block bound to the
induction bound from $e$ onwards to obtain the claim.
Otherwise take the first two steps, of lengths $a_1,a_2$ and
combined mass $M_*$. Let $w$ be the next height, or zero if there
is no third step. Write $C_*=\C(s+a_1)-\C(s)$. Vary the first
height $u$ and set the second to $v=(M_*-a_1u)/a_2$. The constraints
$u\ge v\ge w$ and $a_1u\le C_*$ give exactly the interval
\[
 \frac{M_*}{a_1+a_2}\le u\le
 \min\left\{\frac{C_*}{a_1},\frac{M_*-a_2w}{a_1}\right\}.
\]
It contains the current height. All choices satisfy $u\le1$
because $C_*\le a_1$, and the prefix bound between endpoints
again follows by concavity.

At the lower endpoint the two steps merge, so induction applies
from $s$. At the upper endpoint either the first step ends
at a tight point, as above, or the second height equals $w$.
In the latter case the second and third steps merge and induction
again applies from $s$. If there is no third step and $v=0$,
the first step already brings the mass to one, forcing tightness.
Thus the bound holds at both endpoints. The sum of the two
scores is convex in $u$ and the score beyond them is unchanged,
so the bound holds throughout the interval.

Taking $s=0$ gives the bound $\widetilde D(X)$ for the step
profile. The original integral through $L_*$ is therefore at
most $\widetilde D(X)+L\delta$. Let $n\to\infty$ and then
$L_*\to\infty$, using $f(x,\T(x))\le L\T(x)$.

\subsection{How to bound every partition}
Suppose first that every block ends on the grid. Once we know
where the last block starts, its height is determined, and we
can choose the preceding blocks independently. Indeed, the
slopes of successive chords of $\C$ are automatically in
nonincreasing order. The maximum up to $x_j$ can therefore be
found by trying the $j$ possible starts of the last block
and adding its integral to the maximum up to that point.

The actual partition may have endpoints anywhere, even beyond
$X$. Moreover, there is no bound on the number of blocks,
so a fixed rounding error per block would be of little use.
We construct the function $\widetilde D$ of Section~\ref{blocks}
by linear interpolation from values $D_j$ at the grid points,
extending it constantly beyond $X$.

\paragraph{Grid endpoints.}
For $0\le i<j\le m$, define the width, mean slope, and integrated
score at height $t$ for $[x_i,x_j)$ by
\[
 w_{ij}=x_j-x_i,\qquad
 t_{ij}=\frac{\C(x_j)-\C(x_i)}{w_{ij}},\qquad
 \mathcal F_{ij}(t)=\sum_{k=i+1}^j w_k f_k(t).
\]
For the grid alone, the least possible $D_j$ given the earlier
values would be $\max_{i<j}\{D_i+\mathcal F_{ij}(t_{ij})\}$.
We determine how much to increase the block scores
$\mathcal F_{ij}(t_{ij})$ so that the interpolated bound
also holds between nodes and past the last node.

\paragraph{Partial cells.}
The difficulty with interpolating $D_j$ is that a small
change of endpoint affects the height everywhere on a block.
As we extend a block by a fraction $\xi$ of an adjacent
cell, its length and mass, as well as the proposed bound
$\widetilde D(e)-\widetilde D(s)$, interpolate with weights
$1-\xi,\xi$ between their values for the short and full
blocks. The height, however, is a ratio. If the two lengths
are $w_{\rm s}$ and $w_{\rm f}$, the two heights enter with
weights proportional to $(1-\xi)w_{\rm s},\xi w_{\rm f}$.

For example, halfway between lengths $1$ and $2$, the full
block gets half the weight in the bound but two thirds in
the height.

It suffices to correct for \emph{one} partial cell. Indeed,
if both endpoints are interior to cells, we can move them
together so as to keep the height fixed. Both the score and
the proposed bound then vary linearly until an endpoint hits
the grid. We give the details in the proof below.

For one partial cell we add a correction $\Delta_{ij}$ to the
score of the full block $[x_i,x_j)$. Interpolation then allows
an error of $\xi\Delta_{ij}$. A single cell has constant slope,
so $\Delta_{i,i+1}=0$. For $j\ge i+2$, write $k$ for the cell
added to the shorter block $[x_p,x_r)$. The choices are
\[
 (k,p,r)=(j,i,j-1)\quad\text{and}\quad(i+1,i+1,j)
\]
for an extension on the right or left, respectively.

At height $t$, compare the score per unit length on the added
cell with the average on the short block. Their difference is
$E(t)=f_k(t)-\mathcal F_{pr}(t)/w_{pr}$. The interpolation error
depends on the \emph{change} in this difference between the two
heights. Take $\Delta_{ij}$ to be the maximum of zero and the
two values of $w_k[E(t_{pr})-E(t_{ij})]$, namely
\begin{equation}\label{blockcorrection}
 w_k\left[f_k(t_{pr})-f_k(t_{ij})
      -\frac{\mathcal F_{pr}(t_{pr})-\mathcal F_{pr}(t_{ij})}{w_{pr}}\right].
\end{equation}

\paragraph{Blocks extending beyond $X$.}
Once the right endpoint reaches $X$, moving it farther right
leaves the block mass unchanged. For $s<X\le e$,
concavity puts $\C(s)$ above the chord from $(0,0)$ to $(e,1)$,
so $\C(s)\ge s/e$. Hence $t=(1-\C(s))/(e-s)\le1/e\le1/X$.
For $s\ge X$ the height is zero.
Averaging preserves \eqref{tailf}, so at positive
height $t$ the score per unit mass is at most
$(1+B)H(t)/t-B c a$. Convexity and $H(0)=0$ make $H(t)/t$
increasing, giving the uniform bound
$\Lambda_{\rm tail}=(1+B)X H(1/X)-B c a$. A block from $x_i$
to any point at or beyond $X$ therefore has score at most
$(1-\C(x_i))\Lambda_{\rm tail}$, also valid at height zero.
At the last grid point we need both this bound and the corrected
score, since an endpoint can lie just inside the final cell.

\paragraph{The recurrence.}
Combining the two requirements, assign the block from node $i$
to node $j$ the bound
\[
 S_{ij}=
 \begin{cases}
 \mathcal F_{ij}(t_{ij})+\Delta_{ij},&j<m,\\
 \max\{\mathcal F_{im}(t_{im})+\Delta_{im},\ (1-\C(x_i))\Lambda_{\rm tail}\},&j=m,
 \end{cases}
\]
and let $D_j$ be the maximum sum of these bounds over partitions
of $[0,x_j)$ with endpoints on the grid. Maximizing over the
start of the last block gives
\begin{equation}\label{partitionrecurrence}
 D_0=0,\qquad
 D_j=\max_{0\le i<j}\{D_i+S_{ij}\}\quad(1\le j\le m).
\end{equation}

\begin{lemma}[Partition bound]\label{partitionbound}
For every nonincreasing $\T:[0,\infty)\to[0,1]$ satisfying \eqref{polymajor},
$\int_0^\infty f(x,\T(x))\dd x\le D_m$.
By monotonicity, any upper bounds on $S_{ij}$ may be used in
\eqref{partitionrecurrence}.
\end{lemma}
\begin{proof}
We prove the bound for any values with $D_0=0$ and
$D_j-D_i\ge S_{ij}$ for $0\le i<j\le m$. These inequalities hold
for \eqref{partitionrecurrence} and also when we use upper bounds
for $S_{ij}$ in that recurrence. Interpolate $D_j$ linearly to
obtain $\widetilde D$, constant after $X$.
For any $0\le s<e$ and $t=t(s,e)$, we prove
\begin{equation}\label{arbitraryblock}
 \int_s^e\bar f(x,t)\dd x\le \widetilde D(e)-\widetilde D(s).
\end{equation}
For grid endpoints the assumed inequalities give the stronger
bound $D_j-D_i\ge\mathcal F_{ij}(t_{ij})+\Delta_{ij}$.

\smallskip
\noindent\emph{An endpoint beyond the grid.}
Suppose $e\ge X$. If $s\ge X$, both sides vanish. Otherwise
the bound for blocks extending beyond $X$ gives a score of
at most $(1-\C(s))\Lambda_{\rm tail}$.
At every node $x_i$ the recurrence gives
$D_m-D_i\ge(1-\C(x_i))\Lambda_{\rm tail}$, with equality for
$i=m$. Since $D_m-\widetilde D(s)$ and $(1-\C(s))\Lambda_{\rm tail}$
are affine on each cell, the same comparison holds throughout
the grid.

\smallskip
\noindent\emph{Reduction to one partial cell.}
Within one cell, \eqref{arbitraryblock} follows by scaling the bound
for the whole cell. The slope of $\C$ is constant there, as are
$\bar f(\cdot,t)$ and the slope of $\widetilde D$.

For a block meeting several cells, we would like to slide one
endpoint to a grid point. Moving just that endpoint changes
the height everywhere. So let the other endpoint move as well,
holding $t$ fixed. If $u_{\rm L},u_{\rm R}$ are the lengths
used in the outer cells, with slopes $\C'_{\rm L},\C'_{\rm R}$,
and $w_{\rm mid},\mu_{\rm mid}$ the width and mass under $\C'$
of the intervening full cells, this requires just
\[
 (\C'_{\rm L}-t)u_{\rm L}+(\C'_{\rm R}-t)u_{\rm R}
     =t w_{\rm mid}-\mu_{\rm mid}.
\]
The allowed lengths form a rectangle. Along the line just
described (any line if both coefficients vanish), the score
minus its proposed bound is affine. Its maximum is therefore
attained on the boundary. There a cell is empty or full, so
at least one endpoint is on the grid. If the entire block
has vanished, both sides of \eqref{arbitraryblock} are zero.

\smallskip
\noindent\emph{The interpolation calculation.}
The remaining case extends a nonempty grid block $[x_p,x_r)$ by a
fraction $\xi\in[0,1]$ of cell $k$ as in \eqref{blockcorrection}.
Its full extension is $[x_i,x_j)$. For the shorter and full blocks, write
\[
 (w_{\mathrm{s}},t_{\mathrm{s}})=(w_{pr},t_{pr}),\qquad
 (w_{\mathrm{f}},t_{\mathrm{f}})=(w_{ij},t_{ij}).
\]
The new length is $w_\xi=w_{\mathrm{s}}+\xi w_k$.
Both mass and length interpolate linearly, so the new height is
\[
 t_\xi=\frac{(1-\xi)w_{\mathrm{s}}t_{\mathrm{s}}+\xi w_{\mathrm{f}}t_{\mathrm{f}}}{w_\xi}.
\]
With $A(t)=\mathcal F_{pr}(t)/w_{\rm s}$ the short block's
mean score per unit length, recall $E(t)=f_k(t)-A(t)$. The
extended block has score
\[
    w_\xi A(t)+\xi w_k E(t).
\]
This \emph{sum} is convex in $t$ (it is the actual score).
We need no convexity of $E$ alone.

Let $\zeta=\xi w_{\rm f}/w_\xi$. Apply convexity with weights
$1-\zeta,\zeta$ at $t_{\rm s},t_{\rm f}$. On multiplying by
$w_\xi$ the weights become $(1-\xi)w_{\rm s},\xi w_{\rm f}$,
precisely those needed to price the $A$ part by ordinary
interpolation. Hence the score at $t_\xi$ is at most
\[
\begin{aligned}
 &(1-\xi)w_{\rm s}A(t_{\rm s})+\xi w_{\rm f}A(t_{\rm f})
   +\xi w_k[(1-\zeta)E(t_{\rm s})+\zeta E(t_{\rm f})]\\
 &\quad=(1-\xi)\mathcal F_{pr}(t_{\rm s})
       +\xi\mathcal F_{ij}(t_{\rm f})
       +\xi(1-\zeta)w_k[E(t_{\rm s})-E(t_{\rm f})].
\end{aligned}
\]
Only the last term is left over. By \eqref{blockcorrection}
it is at most $\xi\Delta_{ij}$, exactly the allowance obtained
by interpolating the correction on the full block. This proves
\eqref{arbitraryblock}, since
$(1-\xi)(D_r-D_p)+\xi(D_j-D_i)=\widetilde D(e)-\widetilde D(s)$.

By Section~\ref{blocks}, \eqref{arbitraryblock} gives the
bound $\widetilde D(X)=D_m$ for every admissible profile.
\end{proof}

\subsection{Application to the load inequality}\label{checks}
Return to the profile $\T$ of Section~\ref{biganalytic}. On a
rectangle in $(d,v)$, choose a concave polygon $\C\ge C_+$ as in
Appendix~\ref{polygon}. By \eqref{prefix} and \eqref{common},
$\T$ satisfies \eqref{polymajor}. The properties required of $f$ were
proved in \eqref{monoslope}--\eqref{tailf}.
Choose $y$ constant on each grid cell. At fixed height $t$, averaging
$f$ preserves its integral over every full cell. Thus
$\mathcal F_{ij}(t)=\int_{x_i}^{x_j} f(x,t)\dd x$, and subtracting
the values of \eqref{integratedprofile} at the two endpoints gives
\begin{equation}\label{blockprimitive}
 \mathcal F_{ij}(t)=(x_j-x_i)H(t)+B[R(x_j,t)-R(x_i,t)] .
\end{equation}
In particular, $w_k f_k(t)=\mathcal F_{k-1,k}(t)$, so the corrections
require no new integrals.

\begin{proof}[Conclusion of Proposition~\ref{bigclockprop}]
Appendix~\ref{bigcheck} verifies that $2014$ closed rectangles
cover the region of possible pairs $(d,v)$ derived in
Section~\ref{biganalytic}.
For each rectangle, Appendices~\ref{polygon} and~\ref{partitioncheck}
verify a choice of $B,c,y,\C$ with $2d_1\le B\le12$ and
$1/2\le c\le1$. The function $y$ is nonincreasing with values
in $[0,1]$ and compact support. In every case, $\tau\ge0$ and
\begin{equation}\label{finalgap}
 D_m+K_1-1-Bd_0(1-ca)-\tau v_0
 \ <-4\cdot10^{-6}.
\end{equation}
Lemma~\ref{partitionbound} bounds the integral in \eqref{boxgoal}
by $D_m$. Thus the left side of \eqref{finalgap} bounds the
weighted excess at $a$ for every profile in the rectangle.
The same $B$ lies in $[2d,12]$ throughout the rectangle, and
each load decreases as we pass from $a$ to $\ga<a$. The bound
over all partitions therefore gives \eqref{casebig}, the required
margin for intermediate speeds.
\end{proof}

\section{The lower bound for general laws}\label{finish}
Since $q\ge1/n$, even the margin proportional to $q$ allows
an increase in $g$ of order $1/n$. The coefficient in
\eqref{result} comes from using one increase that works
in all three cases.

The fixed point is needed only once, at the IID constant.
With speeds chosen there, we can increase the target a little
even if the largest load subsequently moves to another label.

\begin{proof}[Proof of the lower bound in Theorem~\ref{main}]
For $n=1$ we have $V=M$. Assume $n\ge2$ and retain the density
assumptions for now. Choose speeds by Lemma~\ref{fp} at $g=\ga$
with $\delta=10^{-7}/n$.

If $d\ge 0.802$, Section~\ref{ranges} gives $L_{\max}<0.998$.
For $d<0.802$ we use \eqref{reweight}. Since the numerator is
negative in both propositions, an upper bound on the denominator
gives an upper bound on the quotient.
\begin{itemize}
\item If $q\le 0.01$, take $\lambda_i=(1-1.45\alpha_i)^{-1}$.
These multipliers increase with speed and are at most $1/0.855$
since $\alpha_i\le d\le\sqrt q\le0.1$. Proposition~\ref{smallclockprop}
bounds the numerator by $-10^{-4}q$.
\item If $q>0.01$, index a fastest label by $1$ and take $B$ from
Proposition~\ref{bigclockprop}. The multipliers $\lambda_1=1+B$
and $\lambda_i=1+2\alpha_i$ for $i\ne1$ respect the speed order
since $B\ge2d$. A tie for the largest speed causes no problem
by Lemma~\ref{fp}. All multipliers are at most $13$, and
\eqref{casebig} bounds the numerator by $-4\cdot10^{-6}$.
\end{itemize}
The denominator $\sum_i\alpha_i\lambda_i$ in \eqref{reweight}
is at most the largest multiplier. Thus for $d<0.802$ the
available margin at $g$, using $q\ge1/n$ and $n\ge2$, satisfies
\[
\begin{aligned}
 1-L_{\max}
 &\ge\min\left\{\frac{0.855\cdot10^{-4}}{n},\frac{4\cdot10^{-6}}{13}\right\}
       -\frac{10^{-7}}n\\
 &\ge\left(\frac8{13}-\frac1{10}\right)\frac{10^{-6}}n
   =\frac{67}{130}\,\frac{10^{-6}}n
   \ge16\,\frac{3\cdot10^{-8}}n .
\end{aligned}
\]
When $d\ge0.802$, the margin exceeds $0.002$, so the last
inequality holds in that case as well.

Now increase the target to $g'=g+3\cdot10^{-8}/n$, keeping the
speeds fixed. Neither $T$ nor $-\dd\phi_i$ changes. Since
$g'<3/4$ by Appendix~\ref{root}, for $0\le t\le1$ we have
\[
 0\le P_{g'}(t)-P_g(t)=\frac{g'-g}{(1-g't)(1-gt)}\le16(g'-g).
\]
The other factor $S_i=\ee^{-H_i}$ in \eqref{loads} is at most one
and can only decrease, since $H_i$ is nondecreasing in $g$.
Integrating against the probability measure $-\dd\phi_i$ therefore
bounds the increase in each load by $16\cdot3\cdot10^{-8}/n$.
This is at most the margin just obtained for the largest load.
All loads therefore remain at most one, so Lemma~\ref{arrival}
proves \eqref{result} under the density
assumptions.

For general laws we use two independent perturbations. First
add independent uniform variables on $[0,\xi]$, $0<\xi<1$,
to obtain absolutely continuous laws. Then, independently for
each offer, replace it with probability $\xi$ by an independent
exponential draw $Y$ of rate one. The resulting densities are
positive throughout $(0,\infty)$.

Both $M$ and $V$ can be compared through the maps
$s\mapsto\E\max(s,X_i)$. Uniformly in $s$, the change in the
$i$th map is at most $\xi/2+\xi(\E Y+\E X_i)$. Indeed, adding the
noise changes the maximum by at most the noise itself. On
replacement, compare both maxima with $\max(s,0)$. The original
maximum differs from it by at most $X_i$, the new one by at most $Y$.

For the prophet the errors simply add, as we see by changing
one law at a time and taking for $s$ the maximum of all the
other offers, conditional on their values.

The same bound holds for the player, uniformly in the order.
Indeed, the value for any permutation is the composition of
the corresponding maps evaluated at zero, and each map is
$1$-Lipschitz, so the earlier decisions cannot amplify an
error in a continuation value. We may thus maximize over
permutations. For fixed $n$ the sum of errors tends to zero
(and in particular the perturbed expected maximum is eventually
positive). Letting $\xi\downarrow0$ removes the density assumption
and proves \eqref{result}. Thus the number of offers must tend to
infinity along any sequence approaching $\ga$.
\end{proof}

\subsection{Adaptive order selection}
It makes no difference whether the player chooses the whole
permutation in advance or is free to choose the next label
after each rejection~\cite{hill}.

Whatever the player has observed, the remaining
offers still have their original joint law. If $S$ is the
set of their labels, the optimal expected reward from now
on is therefore given by the recursion
\[
 V(\varnothing)=0,\qquad
 V(S)=\max_{i\in S}\E\max\{X_i,V(S\setminus\{i\})\}.
\]
Indeed, if we start with $i$, the best conditional expected
reward after seeing $X_i$ is the inner maximum, by induction
on $|S|$. Randomizing the first choice can give at most the
outer maximum. Choose a maximizer $i(S)$ for each nonempty $S$.
Under this policy the next choice is already determined,
for every rejection of $i(S)$ leaves the same set
$S\setminus\{i(S)\}$. Thus we can list the successive choices
before seeing a single offer and attain $V$ by stopping as
soon as $X_{i(S)}\ge V(S\setminus\{i(S)\})$.

\section{Sharpness}\label{iid}
For the reverse inequality the classical IID results
\cite{hk,kertz} suffice. We give a direct construction in which the limiting
load $J(g)$ reappears as the time required for the continuation
value to reach a prescribed level.
\begin{proof}[Proof of the upper bound in Theorem~\ref{main}]
Set $g=\ga$. At horizon $n$ we will choose a common law for the
$n$ independent offers so that, for some positive constant $b$,
$V_n\to b$ and $M_n\to b/g$, where
$V_n$ and $M_n$ denote $V$ and $M$ for this law. Count backwards
from the end of play, assigning time $k/n$ to a game with $k$
observations remaining. If the continuation value is $y$, prepending
one offer $X$ increases the value by $\E(X-y)_+$. Thus the rate of
increase over this step of length $1/n$ is $n\E(X-y)_+$.

\paragraph{Choosing the common law.}
We are free to change the common law with $n$. It is easier
to prescribe a law that stays fixed for the \emph{maximum}
of $n$ bounded draws and then add a rare large prize. The
bounded draws will determine how fast the continuation value
slows down as it grows, while the prize will keep it growing
even at the top of the bounded support.

Let $B$ be the quantile function of that bounded maximum,
increasing from $0$ to $b$. Each draw must
then fall below $B(u)$ with probability $u^{1/n}$. This choice
determines the slope of the rate of increase in the preceding
paragraph. In fact, bounded convergence of the difference
quotients gives
\[
 \frac{\mathrm d^+}{\mathrm dy}\,n\E(X-y)_+
       =-n\Prob(X>y).
\]
For the bounded draws alone the right side at $y=B(u)$ is
$-n(1-u^{1/n})\to\log u$. Thus if $p(u)$ is the desired
limiting rate at $B(u)$, we want $p'(u)=B'(u)\log u$.

The bounded maximum contributes $\int_0^1(1-u)B'(u)\dd u$ in
expectation. Allow also a rare prize above $b$, contributing
$p(1)$ both to the limiting rate at $b$ and to the limiting
expected maximum. For the latter to equal $b/g$ we need
\[
 \int_0^1(g^{-1}-1+u)B'(u)\dd u=p(1).
\]
To express this condition entirely in terms of the bounded
part of the law, write the prize contribution $p(1)$ as the
integral of $(up(u))'=p(u)+uB'(u)\log u$, using boundedness
of $p$ at zero. Equating the two integrands suffices and gives
\[
       \frac{B'(u)}{p(u)}=\frac{1}{g^{-1}-1+u(1-\log u)} .
\]
At rate $p(u)$ the time needed to gain $B'(u)\dd u$ is
$B'(u)\dd u/p(u)$. The equation defining the IID
constant says precisely that these times add up to one.
Moreover, the logarithmic derivative $p'/p$ must be
$(B'/p)\log u$. This is the logarithmic derivative of
the fraction on the right. We may therefore take $p$
equal to that fraction, fixing the scale of the prizes,
\[
 p(u)=\frac{g}{1-g+g u(1-\log u)}\quad(0<u\le1),\qquad p(0)=\frac{g}{1-g},
\]
and define
\[
 \tau(u)=\int_0^u p(s)\dd s,\qquad
 B(u)=\int_0^u p(s)^2\dd s,\qquad b=B(1).
\]
We have $\tau(1)=J(g)=1$. Both functions increase strictly, and
$B'/\tau'=p$. Direct differentiation for $0<u<1$ gives
\[
 p'(u)=\log u\,p(u)^2,\qquad \frac{p'(u)}{B'(u)}=\log u .
\]
At $b$ the required rate is still $p(1)=g>0$, whereas a draw
bounded by $b$ would give rate zero there.

\paragraph{The examples and the expected maximum.}
For the bounded part, draw $U$ uniformly on $[0,1]$ and put
$Y=B(U^n)$. Indeed,
\[
 \Prob(Y\le B(u))=u^{1/n},\qquad
 n(1-u^{1/n})\longrightarrow-\log u\quad (0<u\le1).
\]
To supply the gain at the top, independently replace $Y$ by a prize
$H=n+b+1$ with probability $a=g/(nH)$. Call the resulting offer $X$.
Use independent draws for all labels.

The largest of the $n$ bounded draws has distribution function
$u$ at $B(u)$, regardless of $n$. Substituting $y=B(u)$ in its
tail integral gives its mean
\[
 m=\int_0^1 (1-u)p(u)^2\dd u .
\]
Since $H>b$, we have $M_n=(1-a)^n m+[1-(1-a)^n]H$. For every
$0\le k\le n$, Bernoulli's inequality gives
$1-g/H\le(1-a)^k\le1$. Hence
\[
 (1-g/H)g\le [1-(1-a)^n]H
 =aH\sum_{k=0}^{n-1}(1-a)^k\le g .
\]
Thus $M_n\to m+g$. To see that $m+g=b/g$, integrate the identity
\[
 \bigl(g^{-1}-1+u\bigr)p(u)^2
 =p(u)+up'(u)=\frac{\mathrm d}{\mathrm du}[u p(u)].
\]
The product $u p(u)$ is continuous at zero and equals $g$ at one,
so the left side integrates to $b/g-m=g$.

\paragraph{The continuation values.}
We need the continuation value after $n$ iterations, so a
pointwise approximation to a single step would leave open the
possibility of accumulating error near $u=0$. For the bounded
draw, integration of its tail gives
\[
 n\E(Y-B(u))_+=\int_u^1 n(1-s^{1/n})p(s)^2\dd s .
\]
The corresponding limiting integral is
$\int_u^1(-\log s)p(s)^2\dd s=p(u)-g$ by the derivative formula
for $p$. This holds even at zero since $p$ is bounded and $\log s$
is integrable there. The difference of the two tail factors is
nonnegative by $\log x\le x-1$ applied to $x=s^{1/n}$, and
\[
 \int_0^1[-\log s-n(1-s^{1/n})]\dd s=\frac1{n+1}.
\]
Since $p$ is nonincreasing, the error is at most $p(0)^2/(n+1)$
for every lower limit $u$.

Write $F_n(y)=\E\max(X,y)$. Conditioning on replacement gives
\[
 n(F_n(B(u))-B(u))
 = n\E(Y-B(u))_+ +g-\frac{g}{H}\E\max(Y,B(u)).
\]
The last expectation is at most $b$. We obtain
\[
 0\le p(u)-n(F_n(B(u))-B(u))
 \le e_n:=\frac{p(0)^2}{n+1}+\frac{gb}{H}.
\]

To compare the $n$ steps with the curve, let $\tau(u_k)=k/n$ and
$B_k=B(u_k)$ for $0\le k\le n$. For $k<n$, the integral of $p$
over $[u_k,u_{k+1}]$ is $1/n$. Bounding one factor of $p^2$ by its endpoint
values gives
\[
 p(u_{k+1})\le n(B_{k+1}-B_k)\le p(u_k).
\]
Thus $n|F_n(B_k)-B_{k+1}|\le p(u_k)-p(u_{k+1})+e_n$.
Recall that $V_n=F_n^{\,n}(0)$ in any order, where the
superscript denotes iteration. Since $F_n$ is $1$-Lipschitz,
an error at step $k$ costs us at most that much at the end.
The differences of rates telescope, leaving
\[
 |V_n-b|\le\frac{p(0)-p(1)}{n}+e_n\longrightarrow0.
\]
Since $M_n\to b/g>0$, the ratios of these IID examples with
a rare large prize satisfy $V_n/M_n\to g=\ga$. The lower bound
applies to all families, so both infima in Theorem~\ref{main}
equal $\ga$.
\end{proof}

\clearpage
\appendix

\section{Finite certificates}\label{appendix}
\begin{table}[ht]
\centering
\small
\begin{tabular}{@{}lll@{}}
\toprule
Quantity checked & Certified result & Use in the proof\\
\midrule
$\ga$ & $(0.74544032,0.74544034)$ & \eqref{rootdef}\\
Right side of \eqref{smallgoal} & $\le-0.00056$ & Proposition~\ref{smallclockprop}\\
Left side of \eqref{finalgap} & $<-4\cdot10^{-6}$ & Proposition~\ref{bigclockprop}\\
\bottomrule
\end{tabular}
\caption{Bounds certified by the Lean development. The second row is normalized by $q$.
The third is an absolute bound.}
\label{tab:cert}
\end{table}

The enclosure of the root of $J(g)=1$ in the first row of
Table~\ref{tab:cert} enters both subsequent estimates. For
$q\le0.01$ we use both endpoints to bound the right side of
\eqref{smallgoal}. For $q\ge0.01$ and $d\le0.802$ we take the
upper endpoint as the target $a$ in \eqref{finalgap}. Only this
last calculation requires external data, the rectangles in
\texttt{boxes.txt}. The file and the two implementations of
the bounds are in \href{https://github.com/NavneelSinghal/prophet-inequalities/tree/main/lean/inputs/free-order}{\texttt{lean/inputs/free-order/}}.

The reference calculations use arbitrary-precision integers and
rational numbers. At scale $S$, an integer $k$ represents $k/S$.
When bounding a quotient, we take the floor for a lower bound
and the ceiling for an upper bound, even for negative numerators.

\subsection{Root enclosure}\label{root}
Since $J$ is strictly increasing, it suffices to bound $J$ from
above at the lower endpoint and from below at the upper endpoint.
With $u=\ee^{-r}$, the integrand in \eqref{rootdef} becomes
\[
 p_g(u)=\frac{g}{1-g+g u(1-\log u)},\qquad
 p_g(0)=g/(1-g).
\]
The function $u(1-\log u)$ is concave. Since the reciprocal is convex
and decreasing on the positive half-line, $p_g$ is convex on $[0,1]$.
Divide $[0,1]$ into $2^{16}$ equal intervals. On each interval
$[a,b]$, convexity gives
\[
 2p_g((a+b)/2)\le p_g(u)+p_g(a+b-u)\le p_g(a)+p_g(b).
\]
Integrating yields the midpoint lower bound and trapezoidal upper
bound even on the first interval, where the derivative is unbounded.

All quadrature nodes are exact at scale $S=10^{26}$. To evaluate
the logarithm at a positive node, write $u=2^{-k}v$ with
$1/2\le v\le1$, taking the least integer $k\ge0$ for which
$2^ku\ge1/2$. In $-\log u=k\log2-\log v$,
both logarithms can now be computed from the first $96$ terms of
\[
 \mathcal L(x)=-\log(1-x)=\sum_{j\ge1}x^j/j
\]
at $x=1/2$ and $x=1-v$, respectively, with a common error bound.
We round down after each multiplication by $x$. If $\varepsilon_j$
is the accumulated error in $x^j$ in units of $1/S$, then
$x\le1/2$ and exactness of the first power give
\[
 \varepsilon_1=0,\qquad
 \varepsilon_{j+1}\le\varepsilon_j/2+1,\qquad
 \varepsilon_j<2 .
\]
There is at most one more unit of error per term from the
division by $j$, and one for the entire tail, since
$\sum_{j>96}2^{-j}=2^{-96}<1/S$. Thus each sum is low by
at most $96(2+1)+1=289$ units, so an allowance of $289(k+1)$
units suffices for an upper bound on $L=-\log u$.

Since the denominator $1-g+gu(1+L)$ increases with $L$, the
trapezoidal upper sum uses the lower bound on $L$, and the midpoint
lower sum uses the upper bound. Rounding the resulting bounds
outwards to $12$ decimal places gives
\[
 J(0.74544032)\le 0.999999977472,\qquad J(0.74544034)\ge 1.000000015076 .
\]
The numerical inequalities for $d\ge 0.802$ in Section~\ref{ranges}
also follow by rational arithmetic, using the degree-ten Taylor
polynomial of $\exp(1.37)$ as a lower bound.
\subsection{The normalized estimate for dispersed speeds}\label{smcheck}
Recall that $\epsilon$ is the difference between the bound
obtained by using the best estimate in each row and the
actual value of $(U-1)/q$. The two terms in \eqref{smallgoal}
must be estimated for the \emph{same} slack $\epsilon$.
A large slack improves the first
term directly. A small slack restricts the heights $T$ can
reach, and hence reduces the second term. We compute an upper
bound on the integral in \eqref{identityloss} and, from the
same cells, lower bounds on the sums in \eqref{prefixloss}.

We take $g=\ga$ as enclosed in Appendix~\ref{root}, $\kappa=1.45$,
$d_*=0.1$, and $S=10^{20}$. With $N=256$, each of the $r$ and
$z$ axes has $16N$ finite cells of width $1/N$, indexed from zero,
and a final cell $[16,\infty)$. At each finite grid point $x$,
the sign of the Taylor remainder gives lower and upper bounds on
$\exp(-x)$ from the degree-$79$ and degree-$80$ Taylor polynomials,
respectively. We evaluate them exactly before rounding outwards.

\paragraph{Cell bounds and masses.}
To bound $R_0(z)-100D(r,z)$ in \eqref{point} from above, we need
an upper bound on $R_0$ and a lower bound on $D$. On each finite
$z$ cell $[z_0,z_1]$, put $u_*=\min(d_*z_1,1)$. The second factor
in \eqref{smprod} is at most $1/2+u_*/3+u_*^2/6$. We multiply
this by the maximum of $z\ee^{-z}$ on the cell, attained at the
endpoint closest to $1$ since $1$ is a grid point.

The slope loss $D(r,z)$ vanishes when $r=z$. Moving either variable
away from the other increases the loss, as seen from
\[
 \partial_r D=(r-z)\ee^{-r}/z,\qquad
 \partial_z D=\big[(1+r)\ee^{-r}-(1+z)\ee^{-z}\big]/z^2.
\]
Thus the minimum on two overlapping cells is zero, and on disjoint
cells it occurs at the two closest endpoints. At $r=k/N$ and
$z=\ell/N>0$, we have
\[
 D(r,z)=\big[N\ee^{-\ell/N}+(\ell-k-N)\ee^{-k/N}\big]/\ell .
\]
For a positive coefficient we use the lower exponential bound,
and for a negative coefficient the upper bound. Since $D\ge0$,
we can raise any negative result to zero. Subtracting $100$ times
this lower bound from the upper bound on $R_0$ gives
$A^{\rm cell}_{hj}$.

For $z\ge16$, the bound $16\ee^{-16}$ suffices since
$R_0(z)=z\ee^{-z}$ is decreasing there and $D\ge0$. For $r\ge16$
we take $A(t)=1$ since $R_0\le1$. This last row contributes
nothing to the sums in \eqref{prefixloss}, which end at finite
row endpoints.

Using the same table for the unrestricted estimate and the
slack ensures $A_h-A_{hj}\ge0$. Also $A_h\ge0$ by the bound
for the last $z$ cell. The mass of row $h$ is
\[
 P(t_0(r_{h+1}))-P(t_0(r_h))
   =\int_{t_0(r_h)}^{t_0(r_{h+1})}P(t)^2\dd t,
\]
which increases with $g$. We enclose $t_0$ at each endpoint
before evaluating the increasing function $P$.

For the slack in \eqref{prefixloss}, we multiply $A_h-A_{hj}$
by a \emph{lower} bound on the row mass. Take $g=0.74544032$,
round the right value of $P$ down and the left value up, and
replace a negative difference by zero. For the unrestricted
integral in \eqref{identityloss}, we multiply $A_h$ by an
\emph{upper} bound. Taking $g=0.74544034$, reversing both
rounding directions and summing gives
\[
 \int_0^1 P(t)^2 A(t)\dd t\le 0.21548271207093034812 .
\]

\paragraph{Bounding the correction for a given slack.}
Write $A^+$ for this upper bound. Integrate for $B_0$ at nodes
$u_\ell=(\ell/N)^2$, $0\le\ell\le N$. For slack use bins
$[e_k,e_{k+1}]$, $0\le k<N$, with $e_k=4u_k/5$, covering
$0\le\epsilon\le4/5$.

There are two uses of a bin. Its lower endpoint gives
$(U-1)/q\le A^+-e_k$. Its upper endpoint tells us how far
down the table to look for a bound on $T$. For column
$1\le j<16N$ sum the lower bounds in \eqref{prefixloss}
until the sum exceeds $e_{k+1}$. If we reach this point at
row endpoint $r'$, then $T(z)\ge t_0(r')$ anywhere in the
column would force $\epsilon>e_{k+1}$. Use $t_0(r')$ rounded
up and capped at one as the column bound $\overline T_j$.
If the test never succeeds, use $\overline T_j=1$.

For $0<z\le1/N$ use $T(z)\le z$, giving
$(T(z)-u)/z\le1-Nu$. For $z\ge16$ use $T(z)\le1$, giving
$(1-u)/16$. In an intervening column with $\overline T_j\ge u$
we may replace the denominator by its lower bound $j/N$.
A negative numerator cannot improve on $(1-u)/16$. Thus,
including the general upper bound $1-u$, we obtain
$W(u)\le\widehat W^{[k]}(u)$, where
\[
 \widehat W^{[k]}(u)=\min\!\left\{1-u,\ \max\!\left\{1-Nu,\ \frac{1-u}{16},
  \ \max_{1\le j<16N}\frac{N(\overline T_j-u)}{j}\right\}\right\}.
\]
The lines for columns 0 and 1 have the same slope $-N$ and
combine to $N(\max(\overline T_1,1/N)-u)$. The minimum in this
formula need not preserve convexity. It is $W$ itself that
is convex, as a supremum of affine functions, so the chord
between successive upper bounds dominates $W$.
Integrating this chord and bounding
the increasing factor $1/(1-g\kappa yu)$ at the right endpoint
(using $W\ge0$) gives $B_0(y)\le\widehat B^{[k]}(y)$ for
$y\in\{0,d_*\}$, where
\[
 \widehat B^{[k]}(y)=\sum_{\ell=0}^{N-1}
 \frac{(u_{\ell+1}-u_\ell)[\widehat W^{[k]}(u_{\ell+1})+\widehat W^{[k]}(u_\ell)]}
 {2(1-g\kappa y u_{\ell+1})}.
\]
For $\epsilon\ge4/5$ use $W(u)\le1-u$ on the entire interval.
This gives $\widehat B^{[N]}(y)=1/[2(1-g\kappa y)]$, and we may
subtract $e_N=4/5$ from $A^+$. The following single test now
covers all cases at $g=\ga$,
\[
 \max_{0\le k\le N}\left[A^+-e_k+
   \max_{y\in\{0,d_*\}}\frac{g^2\kappa^2 \widehat B^{[k]}(y)-\kappa(1-g)}{1-\kappa y}
                    \right]\le-0.00056 .
\]

\paragraph{Rounding and grouping the bins.}

For either choice of $y$, the bound on $B_0(y)$ is nondecreasing
in $g$ with the column bounds fixed. At a fixed nonnegative bound
on $B_0(y)$, the correction in \eqref{smallgoal} also increases
with $g$. Thus the upper endpoint of Appendix~\ref{root} suffices
in both expressions. In the numerical sum we round each node
bound up at scale $S$. We retain the exact trapezoidal sum for
$y=0$ and round each summand up for $y=d_*$.

To check the bound $-0.00056$ one can combine consecutive bins.
For a group $i\le k\le j$ use $e_{j+1}$ in all prefix tests and
subtract only $e_i$. This gives a common upper bound for the
group. The $22$ groups start at zero and end successively at
\[
 11,14,16,17,18,19,20,21,22,23,24,25,26,27,29,31,35,42,57,101,254,255 .
\]
It suffices to verify an upper bound on every column line at
each node where we improve on $1-u$. For the prefix tests we can
omit any nonnegative row contributions, provided the retained
lower bound still strictly exceeds the threshold.

The grouped checks, together with the test at $k=N$ for
$\epsilon\ge4/5$, give $-0.00056$ as in Table~\ref{tab:cert}.
This proves the bound used in Proposition~\ref{smallclockprop}.

\subsection{The cover and the rectangle records}\label{bigcheck}
For Proposition~\ref{bigclockprop} it suffices to find one
choice of parameters per rectangle for which \eqref{finalgap}
holds at $a=0.74544034$. We need no guarantee that the search
found the best parameters. What we do need is that the verified
rectangles cover every possible fastest speed $d$ and sum $v$
of squared speeds of the other labels.

Each record of \texttt{boxes.txt} specifies one
rectangle. We reduce the coverage check to a collection of interval
inclusions by sorting all distinct horizontal endpoints $d_0,d_1$.
The outermost are $0.01$ and $0.802$.

Two consecutive endpoints $s_0,s_1$ delimit a strip. Any rectangle
meeting its interior spans its full width and may span several
strips. For $s_0\le d\le s_1$, we have
$0.01-s_1^2\le q-d^2\le s_1-s_0^2$, since $0.01\le q\le d$.
Combining this with $0\le v\le\min(1/4,(1-d)^2)$ gives
\begin{equation}\label{coverinterval}
 \max(0,0.01-s_1^2)\le v\le
 \min\{1/4,s_1-s_0^2,(1-s_0)^2\}.
\end{equation}
We check that the vertical intervals of the rectangles spanning
each strip together contain the interval in \eqref{coverinterval}.
For example, start at the upper bound and take a rectangle reaching
it. Continue downwards, requiring each next rectangle to reach
the lower edge of the preceding one, until the lower bound is
covered. Closed rectangles include the strip boundaries.

\begin{figure}[htbp]
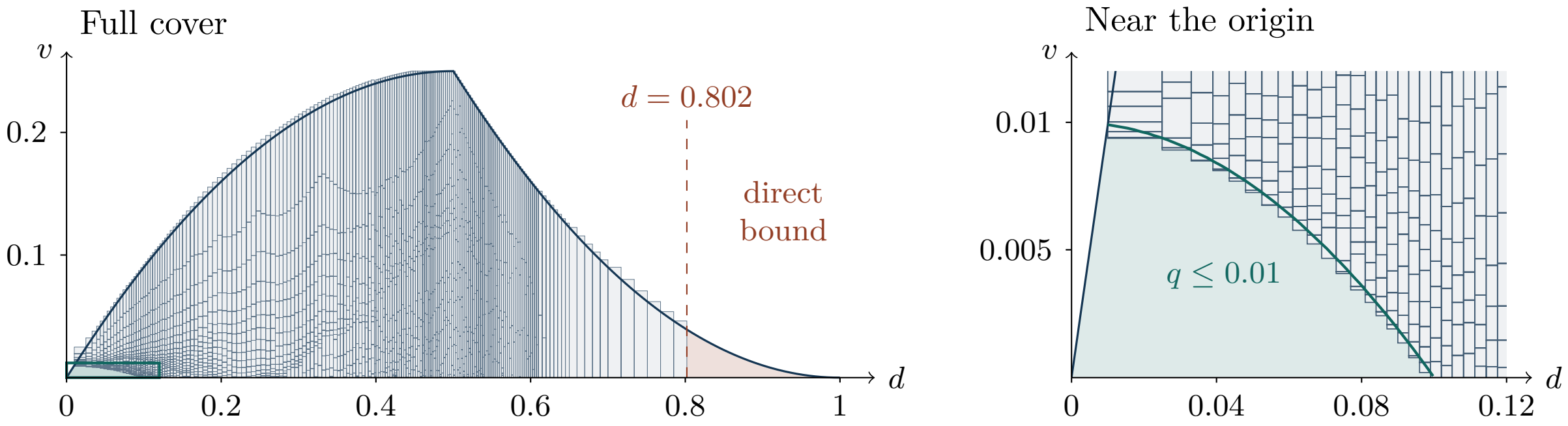

\centering
\begin{tikzpicture}[font=\footnotesize]
 \begin{scope}[x=7.85cm,y=12.45cm]
   \node[anchor=west,font=\small] at (0,.29) {Full cover};
   \fill[rust!16] (.802,0) -- plot[domain=.802:1,samples=26](\x,{(1-\x)^2}) --cycle;
   \fill[accent!24] (0,0)--plot[domain=0:.01,samples=8](\x,{\x*(1-\x)})--plot[domain=.01:.1,samples=20](\x,{.01-\x*\x})--cycle;
   \begin{scope}[draw=ink!68,fill=ink!7,line width=.14pt]
     \def\gridrect#1#2#3#4{\pgfpathrectanglecorners{\pgfpointxy{#1}{#2}}{\pgfpointxy{#3}{#4}}}
     \def\paintgrid{\pgfusepath{fill,stroke}}
     \input{cover-rectangles.tex}
   \end{scope}
   \draw[ink,semithick] plot[domain=0:.5,samples=64](\x,{\x*(1-\x)})--plot[domain=.5:1,samples=64](\x,{(1-\x)^2});
   \draw[rust,dashed] (.802,0)--(.802,.21) node[above] {$d=0.802$};
   \draw[accent,thick] (0,0) rectangle (.12,.012);
   \draw[->] (0,0)--(1.045,0) node[right] {$d$};
   \draw[->] (0,0)--(0,.266) node[left] {$v$};
   \foreach \d in {0,0.2,0.4,0.6,0.8,1}{\draw (\d,0)--(\d,-.004) node[below] {$\d$};}
   \foreach \v in {0.1,0.2}{\draw (0,\v)--(-.008,\v) node[left] {$\v$};}
   \node[rust,align=center] at (.927,.136) {direct\\bound};
 \end{scope}
 \begin{scope}[xshift=10.2cm,x=36.8cm,y=259.375cm]
   \node[anchor=west,font=\small] at (0,.01392) {Near the origin};
   \begin{scope}
     \clip (0,0) rectangle (.12,.012);
     \fill[accent!14] (0,0)--plot[domain=0:.01,samples=8](\x,{\x*(1-\x)})--plot[domain=.01:.1,samples=32](\x,{.01-\x*\x})--cycle;
     \begin{scope}[draw=ink!80,fill=ink!7,line width=.34pt]
       \def\gridrect#1#2#3#4{\ifdim#1pt<.12pt\ifdim#2pt<.012pt\pgfpathrectanglecorners{\pgfpointxy{#1}{#2}}{\pgfpointxy{#3}{#4}}\fi\fi}
       \def\paintgrid{\pgfusepath{fill,stroke}}
       \input{cover-rectangles.tex}
     \end{scope}
     \draw[ink,semithick] plot[domain=0:.013,samples=10](\x,{\x*(1-\x)});
     \draw[accent,thick] plot[domain=.01:.1,samples=50](\x,{.01-\x*\x});
     \node[accent] at (.042,.004) {$q\le0.01$};
   \end{scope}
   \draw[->] (0,0)--(.127,0) node[right] {$d$};
   \draw[->] (0,0)--(0,.01275) node[left] {$v$};
   \foreach \d in {0,0.04,0.08,0.12}{\draw (\d,0)--(\d,-.0002) node[below] {$\d$};}
   \foreach \v in {0.005,0.01}{\draw (0,\v)--(-.0016,\v) node[left] {$\v$};}
 \end{scope}
\end{tikzpicture}
\caption{The $2014$ rectangles in the certificate for Proposition~\ref{bigclockprop}. The upper curve on the left is $\min\{d(1-d),(1-d)^2\}$. To the right of $d=0.802$, the direct bound on the fastest label
suffices. The right panel shows the region $q=d^2+v\le0.01$ of Proposition~\ref{smallclockprop}. The rectangles can extend beyond the required region because the bounds in \eqref{coverinterval} apply to whole strips.}
\label{fig:cover}
\end{figure}

For each rectangle in Figure~\ref{fig:cover}, the record gives
$B,c$, the grid data, and the values of the step function $y$,
which we extend by zero beyond the grid. The supplement specifies
the field order and units. We check $2d_1\le B\le12$,
$1/2\le c\le1$, $0\le y\le1$, that $y$ is nonincreasing, and
that $\tau\ge0$.

The smallest right endpoint $d_1$ in the records is
$25000\cdot10^{-6}=0.025$. Each record specifies points $z$ where
we take tangents to its bound $C_+$ from \eqref{common}. We check
$z>d_1$ for that rectangle, so $z>0.025$ throughout the construction
in Appendix~\ref{polygon}.

\paragraph{The multiplier on the fastest label.}
The extra weight on one label can affect even the sign
of the estimate. Consider line $1981$ of \texttt{boxes.txt}, with
$d\in[0.5975,0.6]$ and $v\in[0.082059,0.162007]$.
Taking $B=2d_1=1.2$ would give label $1$ the smallest
extra weight permitted uniformly on this rectangle. With
the other choices on that line unchanged, the upper bound
computed by \texttt{large.py} in \eqref{finalgap} is then
about $0.03260$. With the recorded $B=9.6$ it is about
$-0.000166$. The larger deduction in \eqref{dualbig} more
than pays for the increased costs. This comparison concerns
one bound with $c,y$ and the grid fixed. It does not rule
out proving the result with a common multiplier rule.

\subsection{A rational polygon above the prefix bound}\label{polygon}
Joining points of the concave curve $C_+$ in \eqref{common} would
give a polygon below the curve. We need $\C\ge C_+$, so we use
intersections of tangents and round the vertices in a way that
preserves this inequality.

For the rest of the appendix take $S=10^{26}$. We compute $k$
exactly and use an integer square root to enclose
$\sqrt{q_+-kd_1^2}$ between multiples of $1/S$. We may take
$\omega$ to be the upper endpoint and $\ell=1-kd_1-\omega$.
We check $k\ge1$, $0\le\omega\le d_1$, $\ell\ge0$ and
$kd_1^2+\omega^2\ge q_+$ by integer comparisons. These are the
conditions used in the proof of \eqref{common}.

At a point $z>d_1$ of tangency, the product $\Theta(z)$ in
\eqref{common} has factors
\[
 \zeta_{d_1}=1-d_1/z,\qquad \zeta_\omega=1-\omega/z,\qquad
 \Theta_0=\zeta_{d_1}^{k-1}\ee^{-\ell/z},\qquad
 \Theta(z)=\Theta_0\zeta_{d_1}\zeta_\omega .
\]
Since $C_+(z)=z[1-\Theta(z)]$, the tangent at $z$ has the form
$x\mapsto \nu+\sigma x$ with
\[
 \nu=z^2\Theta'(z)
   =\ell\Theta(z)+kd_1\Theta_0\zeta_\omega+\omega\Theta_0\zeta_{d_1},\qquad
 \sigma=1-\Theta(z)-\nu/z .
\]
We use an upper bound on $\nu$ for the intercept and lower
bounds on $\nu$ and $\Theta(z)$ for the slope. Both coefficients
are then bounded from above, as required for $x\ge0$. The reference
calculation in \texttt{large.py} allows the full interval for
$\omega$ when forming these bounds, using the corresponding
reversed interval for $\ell$. All factors in the products for
$\Theta(z)$ and $\nu$ are nonnegative, so the resulting bounds
also hold at the chosen upper endpoint for $\omega$.

By Appendix~\ref{bigcheck}, $z>d_1\ge0.025$. Since $0\le\ell\le1$,
we have $0\le\ell/(128z)\le40/128$. On this interval the degree-$23$
and degree-$24$ Taylor polynomials give lower and upper bounds on
$\exp(-\ell/(128z))$, respectively. We enclose successive term
magnitudes by multiplying by $\ell/(128zj)$ at step $j$ and
rounding outwards. For the lower sum we subtract upper bounds
on odd terms and add lower bounds on even terms, reversing these
choices for the upper sum. After checking positivity of the lower
sum, we square both endpoints seven times, rounding outwards at
each step, to bound $\exp(-\ell/z)$.

The exact intersections are no longer needed once we have
the upper lines. Order the lines by increasing $z$, insert
$x$ at the beginning and append the constant $1$. Both bound
$C_+$ because $C_+(x)\le\min(x,1)$. We check that slopes
decrease strictly and intercepts increase strictly.

The danger in rounding an intersection is that the segment
joining two rounded vertices might dip below the curve.
Two consecutive vertices, however, have one upper line in
common. If \emph{both} lie above that line or on it, so
does the whole segment between them.

We therefore round the abscissa of each intersection to a
multiple of $1/S$ and round up the \emph{larger} of the two
ordinates there. At the first intersection we round the
abscissa up to stay on the steeper line $x$. Elsewhere
we round it down, choosing the second line of the pair.
Thus the first and last ordinates are exact and the last
is $1$. At both ends of each intervening segment we check
the inequality against the common line by clearing positive
denominators. The initial segment lies on $x$, so this proves
$\C\ge C_+$ throughout.

The record specifies $N$ tangent abscissas and $p$ initial cells.
We divide the initial segment into $p$ equal pieces and round the
interior subdivision points down to multiples of $1/S$ along the
line $x$. Appending the $17$ flat cells of the record at height
$1$ gives $m=p+N+17$ cells. To check concavity after rounding, we
verify that the abscissas increase and compare slopes by integer
cross products. The slopes are nonincreasing and lie in $[0,1]$.
The last abscissa $X$ satisfies $1\le X\le2048$.

\subsection{Arithmetic for the partition bound}\label{partitioncheck}
The recurrence \eqref{partitionrecurrence} uses only upper
bounds for $S_{ij}$. Inside a single block calculation the
direction of rounding matters. The correction
\eqref{blockcorrection} subtracts some scores and adds others,
so each score needs a two-sided enclosure. The absolute error
bound below is valid on every rectangle.

\paragraph{Logarithms.}
To reuse the same table of logarithms for all scores, write
$u_0=\lfloor1000u\rfloor/1000$ for $0\le u\le0.94$. Then
$1-u=(1-u_0)(1-w)$ with $w=(u-u_0)/(1-u_0)\le1/60$, so
$\mathcal L(u)=\mathcal L(u_0)+\mathcal L(w)$.
We tabulate $1200$-term lower sums for the first term. For the
second, we round $w$ down to scale $S$ and use $15$ terms.
Both omitted tails are at most $1/S$, even with the geometric
bound $u^{j+1}/(1-u)$ after $j$ terms at argument $u$.

For either series at its rounded argument, each multiplication
loses less than one unit of $1/S$ and cannot magnify earlier errors.
The $j$th power thus loses less than $j$ units. Dividing by $j$
reduces this to less than one unit, and rounding down costs less
than one more. For $0\le v\le u<1$ we have
$\mathcal L(u)-\mathcal L(v)=\log((1-v)/(1-u))\le(u-v)/(1-u)$.
Thus rounding $w\le1/60$ down costs at most two units.
Including both tails, the total loss is at most
$2(1200+15)+2+2=2434$ units. The calculation
uses the looser bound of $40000$ units throughout.

\paragraph{Integrated scores.}
Recall $H(t)=\mathcal L(at)$. At a grid node $x>0$, the positive
part in $\mathcal A(x,t')$ contributes to $R(x,t)$ only when
$at'>1-\rho(x)/c$. Restrict the threshold to $[0,a]$ by setting
$b=\min(a,\max(0,1-\rho(x)/c))$. If $at\le b$, the integral
vanishes. Otherwise, on $b/a<t'<t$ we have
$P(t')\mathcal A(x,t')=x\rho(x)P(t')-xca$ since
$P(t')(1-at')=a$. Integrating from $b/a$ to $t$ gives a formula
valid in both cases,
\begin{equation}\label{primitive}
 R(x,t)=x\{\rho(x)[H(t)-\mathcal L(b)]_+-c[at-b]_+\}.
\end{equation}
As before, $R(0,t)=0$. The products $x\rho(x)=x-Y(x)$ are exact
at scale $S^2$. We round $at$ and $b$ down to scale $S$ before
taking logarithms. The rounding bound above applies with
$u\le a$, so we allow ten additional units per logarithm since
$1/(1-a)\le10$. Thus $E_{\rm err}/S$, with
$E_{\rm err}=40010$, bounds the error in each logarithm.

Taking a positive part cannot increase absolute error. In
\eqref{primitive} the first positive part therefore has error at
most $2E_{\rm err}/S$ and the second at most $2/S$. Since
$0\le\rho(x),c\le1$, the error in $R(x,t)$ is at most
$x(2E_{\rm err}+2)/S$. We evaluate \eqref{blockprimitive} at
scale $S^4$ with no further rounding.

The score in \eqref{blockprimitive} involves one value of $H$
and two of $R$. For a whole block or a single cell, the absolute
error is therefore at most
\[
 \frac{2048}{S}\big[E_{\rm err}+24(2E_{\rm err}+2)\big]<10^{-15}=: \eta_{\rm err} ,
\]
since $2B\le24$ and both abscissas are at most $2048$.

We add $\eta_{\rm err}$ to the computed score $\mathcal F_{ij}(t_{ij})$.
For a difference of two scores, the errors can have opposite signs,
so we add $2\eta_{\rm err}$. We first reverse the subtraction in
the second difference of \eqref{blockcorrection} so that both
differences have positive coefficients. Using
$\mathcal F_{k-1,k}(t)=w_k f_k(t)$ for a single cell, we obtain
the following upper bound for each of the two choices in
\eqref{blockcorrection},
\[
 \widehat{\mathcal F}_{k-1,k}(t_{pr})-\widehat{\mathcal F}_{k-1,k}(t_{ij})+2\eta_{\rm err}
 +\frac{w_k}{w_{pr}}\left[
 \widehat{\mathcal F}_{pr}(t_{ij})-\widehat{\mathcal F}_{pr}(t_{pr})+2\eta_{\rm err}\right],
\]
where hats denote the calculated scores. We round the last product
up even if the bracket is negative. For $j\ge i+2$, the maximum
of zero and the two results bounds $\Delta_{ij}$ from above.
For blocks ending at $X$ we also need an upper bound on
$\Lambda_{\rm tail}$, which we obtain by adding $E_{\rm err}/S$
to the approximation of $H(1/X)$.

In \eqref{partitionrecurrence} we maximized over the last
block. The certificate runs the same argument backwards.
It retains one upper bound for each starting node and tests
it against every possible \emph{first} block from that node,
with the rest of the interval already accounted for. Writing
$\widehat S_{ij}$ for the upper bounds just obtained, the
right-to-left recurrence uses suffix bounds satisfying
\[
 D^{\rm tail}_m=0,\qquad
 D^{\rm tail}_i-D^{\rm tail}_j\ge\widehat S_{ij}
 \quad(0\le i<j\le m).
\]
For each pair we compare the difference with the uncorrected
score including its error allowance, and for $j\ge i+2$ also
with that score plus each of the two corrections. Multiplying
by $w_{pr}>0$ in the latter checks is equivalent to rounding
the quotient up, since the proposed bounds are integers at
scale $S^4$. For $j=m$ we check the tail bound as well.
Setting $D_j=D^{\rm tail}_0-D^{\rm tail}_j$ gives $D_0=0$ and
$D_j-D_i\ge S_{ij}$, exactly the inequalities used in the proof
of Lemma~\ref{partitionbound}. Hence $D^{\rm tail}_0$ bounds the
full integral.

\paragraph{The other terms.}
The terms $K_1$ and $-\tau v_0$ in \eqref{finalgap} require an
upper bound on $K_1$ and a lower bound on $\tau$, since $v_0\ge0$.
For $K_1$ we round $\theta y$ up, which can only increase $\Psi$.
Indeed, for $0\le x\le u<1$, applying the tangent bound with
parameter $u$ at $h=\mathcal L(x)$ gives
$\Psi(u)-\Psi(x)\ge(u-x)\mathcal L(x)\ge0$.
The rounded value $u$ is below $0.94$ because $\theta\le12/13$
and $y\le1$. We use a lower bound on
$\mathcal L(u)=-\log(1-u)$ since its coefficient in
$\Psi(u)=u-(1-u)\mathcal L(u)$ is nonpositive.

The integral subtracted in $\tau$ is a rational sum because $y$
is a step function. At scale $S^4$ we round this sum up, check
that the resulting lower bound on $\tau$ is nonnegative, and round
its product with $v_0$ down. Write $U_*$ for the integer upper bound
on $S^4(D^{\rm tail}_0+K_1)$ and $V_*$ for the integer lower bound
on $S^4[1+Bd_0(1-ca)+\tau v_0]$. The strict test for
\eqref{finalgap} is
\[
 10^6 U_*+4S^4+1\le10^6 V_* .
\]

\paragraph{Completing the rectangle checks.}
The witness file contains $2014$ rectangles in $182$ strips. If
$m$ is the number of cells of a grid, the number of pairs of its
endpoints with $i<j$ is $m(m+1)/2$. Reading the grid sizes from
\texttt{boxes.txt} gives a maximum of $264$ cells and a total of
$13{,}834{,}730$ such pairs. The Lean certificate checks the
strict test above for every rectangle, giving the third row of
Table~\ref{tab:cert}.

The code supplement also includes a separate implementation using
different grids for the small-$q$
calculation and different enclosures for the polygon and block scores.

\phantomsection\pdfbookmark[1]{AI usage disclosure and revision notes}{fo-disclosure}
\section*{AI usage disclosure and revision notes}
The author developed the main approach, and discussed mathematical ideas
with large language models to help rule out some alternative approaches.
The author used AI assistance in proving mathematical results and
formalizing the proofs in Lean. The author also used large language models
to help write the manuscript. The author takes full responsibility for
the correctness of the mathematical results and their formalization.
The Lean source code and development history are available at
\url{https://github.com/NavneelSinghal/prophet-inequalities}.

Future revisions are
expected to improve the presentation further.

\clearpage\pdfbookmark[1]{References}{fo-references}
\begingroup\raggedright\endgroup
\end{document}